\documentclass[11pt,a4paper]{article}
\usepackage{./ArticleRAB}
\usepackage[british]{babel}
\usepackage{microtype}
\usepackage{amsmath}
\usepackage{amssymb}
\usepackage{graphicx}
\usepackage{enumitem}
\usepackage{stackengine}
\usepackage{array}
\usepackage{booktabs}
\usepackage{tabularx}
\usepackage{multirow}
\usepackage{arydshln}
\usepackage{float}
\usepackage[export]{adjustbox}
\usepackage{xparse}
\usepackage{makecell}
\usepackage{setspace}
\usepackage{comment}
\usepackage[numbers,sort&compress]{natbib}
\usepackage{academicons}
\usepackage[acronym]{glossaries}

\hypersetup{
    pdftitle={High-energy astrophysical tests of Lorentz symmetry},
    pdfauthor={Rafael Alves Batista}
}
\newacronym{AdS}{AdS}{anti--de-Sitter}
\newacronym{AdS/CFT}{AdS/CFT}{anti--de-Sitter / conformal field theory}
\newacronym{AI}{AI}{artificial intelligence}
\newacronym[\glslongpluralkey = {active galactic nuclei}]{AGN}{AGN}{active galactic nucleus}
\newacronym{ALP}{ALP}{axion-like particle}
\newacronym{ANITA}{ANITA}{Antarctic Impulsive Transient Antenna}
\newacronym{ANTARES}{ANTARES}{Astronomy with a Neutrino Telescope and Abyss environmental RESearch}
\newacronym{BAO}{BAO}{baryon acoustic oscillation}
\newacronym{BH}{BH}{black hole}
\newacronym{BSM}{BSM}{beyond the Standard Model}
\newacronym{CC}{CC}{charged current}
\newacronym{CFT}{CFT}{conformal field theory}
\newacronym{CMB}{CMB}{cosmic microwave background}
\newacronym{CNuB}{C$\nu$B}{cosmic neutrino background}
\newacronym{CP}{CP}{charge and parity}
\newacronym{CPT}{CPT}{charge, parity, and time reversal}
\newacronym{CR}{CR}{cosmic ray}
\newacronym{CRB}{CRB}{cosmic radio background}
\newacronym{CTAO}{CTAO}{Cherenkov Telescope Array Observatory}
\newacronym{DCL1}{DCL1}{deformed composition law 1}
\newacronym{DE}{DE}{dark energy}
\newacronym{DGRB}{DGRB}{diffuse gamma-ray background}
\newacronym{DM}{DM}{dark matter}
\newacronym{DNuB}{D$\nu$B}{diffuse neutrino background}
\newacronym{DSA}{DSA}{diffusive shock acceleration}
\newacronym{DSR}{DSR}{deformed special relativity}
\newacronym{EAS}{EAS}{extensive air shower}
\newacronym{EBL}{EBL}{extragalactic background light}
\newacronym[\glslongpluralkey = {effective field theories}]{EFT}{EFT}{effective field theory}
\newacronym{EGMF}{EGMF}{extragalactic magnetic field}
\newacronym{EM}{EM}{electromagnetic}
\newacronym{FLRW}{FLRW}{Friedmann-Lemaître-Robertson-Walker}
\newacronym{FoV}{FoV}{field of view}
\newacronym{FRB}{FRB}{fast radio burst}
\newacronym{GCOS}{GCOS}{Global Cosmic-ray Observatory}
\newacronym{GC}{GC}{Galactic centre}
\newacronym{GCR}{GCR}{Galactic cosmic ray}
\newacronym{GMF}{GMF}{Galactic magnetic field}
\newacronym{GR}{GR}{general relativity}
\newacronym{GRAND}{GRAND}{Giant Radio Array for Neutrino Detection}
\newacronym{GRB}{GRB}{gamma-ray burst}
\newacronym{GW}{GW}{gravitational wave}
\newacronym{GZK}{GZK}{Greisen-Zatsepin-Kuzmin}
\newacronym{GUT}{GUT}{grand unified theory}
\newacronym{HAWC}{HAWC}{High-Altitude Water Cherenkov observatory}
\newacronym{HE}{HE}{high energy}
\newacronym{HECR}{HECR}{high-energy cosmic ray}
\newacronym{IACT}{IACT}{imaging atmospheric Cherenkov telescope}
\newacronym{IGM}{IGM}{intergalactic medium}
\newacronym{IGMF}{IGMF}{intergalactic magnetic field}
\newacronym{IGRB}{IGRB}{isotropic gamma-ray background}
\newacronym{IRF}{IRF}{instrument response function}
\newacronym{ISM}{ISM}{interstellar medium}
\newacronym{ISRF}{ISRF}{interstellar radiation field}
\newacronym{KK}{KK}{Kaluza-Klein}
\newacronym{KM3NeT}{KM3NeT}{Cubic Kilometre Neutrino Telescope}
\newacronym{LHAASO}{LHAASO}{Large High Altitude Air Shower Observatory}
\newacronym{LHC}{LHC}{Large Hadron Collider}
\newacronym{LCDM}{$\Lambda$CDM}{$\Lambda$ cold dark matter}
\newacronym{LIV}{LIV}{Lorentz invariance violation}
\newacronym{LQG}{LQG}{loop quantum gravity}
\newacronym{LSS}{LSS}{large-scale structure}
\newacronym{MACHO}{MACHO}{massive compact halo object}
\newacronym{MDR}{MDR}{modified dispersion relation}
\newacronym{MOND}{MOND}{modified Newtonian dynamics}
\newacronym{mSME}{mSME}{minimal Standard Model extension}
\newacronym{NC}{NC}{neutral current}
\newacronym{PBH}{PBH}{primordial black hole}
\newacronym{PDF}{PDF}{probability density function}
\newacronym{PDG}{PDG}{Particle Data Group}
\newacronym{PMNS}{PMNS}{Pontecorvo-Maki-Nakagawa-Sakata}
\newacronym{PONE}{P-ONE}{Pacific Ocean Neutrino Experiment}
\newacronym{PSF}{PSF}{point spread function}
\newacronym{QCD}{QCD}{quantum chromodynamics}
\newacronym{QED}{QED}{quantum electrodynamics}
\newacronym{QFT}{QFT}{quantum field theory}
\newacronym{QG}{QG}{quantum gravity}
\newacronym{RNG}{RNG}{random number generator}
\newacronym{RNOG}{RNO-G}{Radio Neutrino Observatory Greenland}
\newacronym{SHDM}{SHDM}{super-heavy dark matter}
\newacronym{SM}{SM}{Standard Model}
\newacronym{SMBH}{SMBH}{supermassive black hole}
\newacronym{SME}{SME}{Standard Model extension}
\newacronym[\glslongpluralkey = {supernovae}]{SN}{SN}{supernova}
\newacronym{SR}{SR}{special relativity}
\newacronym{SUSY}{SUSY}{supersymmetry}
\newacronym{SWGO}{SWGO}{Southern Wide-Field Gamma-ray Observatory}
\newacronym{TA}{TA}{Telescope Array}
\newacronym{TEVES}{TeVeS}{tensor-vector-scalar theory of gravity}
\newacronym{UED}{UED}{universal extra dimension}
\newacronym{UHE}{UHE}{ultra-high energy}
\newacronym{UHECR}{UHECR}{ultra-high energy cosmic ray}
\newacronym{VC}{VC}{vacuum Cherenkov}
\newacronym{VEV}{VEV}{vacuum expectation value}
\newacronym{VHE}{VHE}{very-high energy}
\newacronym{WIMP}{WIMP}{weakly interacting massive particle}

\setTitle{High-energy astrophysical tests of Lorentz symmetry}
\setAuthor{Rafael Alves Batista}
\setInstitution{Sorbonne Université, Institut d'Astrophysique de Paris (IAP), CNRS UMR~7095,\\
    98 bis bd Arago 75014, Paris, France\\[4pt]
    Sorbonne Université, CNRS/IN2P3,\\
    Laboratoire de Physique Nucléaire et de Hautes Énergies (LPNHE),\\
    4 place Jussieu, 75005, Paris, France}
\setEmail{\href{mailto:rafael.alves_batista@iap.fr}{rafael.alves\_batista@iap.fr}}
\setAbstract{
    High-energy cosmic messengers, such as gamma rays, neutrinos, and cosmic rays, have become indispensable tools for probing fundamental physics, providing a natural laboratory that far exceeds the reach of terrestrial particle accelerators. Owing to their extreme energies and vast propagation baselines, which can amplify tiny Planck-scale effects, these messengers offer some of the most promising avenues for testing theories of quantum gravity and for exploring the nature of spacetime itself.
    In this review, I present a critical synthesis of current constraints on deviations from Lorentz invariance, with emphasis on propagation-based observables such as modified interaction thresholds and time-of-flight effects. Particular attention is devoted to astrophysical uncertainties that may affect the interpretation of these observations, and to what these constraints reveal about the viability of detecting quantum-gravity--induced modifications to spacetime symmetries.
}

\begin{document}

\generateHeader
\printAbstract


\tableofcontents

%%%%%%%%%%%%%%%%%%%%%%%%%%%%%%%%%%%%%%%%%%%%%%%%%%%%%%%%%%%%%%%%%%%%%%%%%%%%%%%
%%%%%%%%%%%%%%%%%%%%%%%%%%%%%%%%%%%%%%%%%%%%%%%%%%%%%%%%%%%%%%%%%%%%%%%%%%%%%%%
\onehalfspacing
\section{Introduction}
\label{sec:intro}

Lorentz symmetry lies at the heart of the modern conception of spacetime. It intertwines space and time into a unified four-dimensional  entity -- spacetime -- ensuring that the form of the laws of physics remain invariant for all inertial observers, regardless of their relative motion. One might be tempted to ask ``\textit{relative with respect to what?}'', a question that harkens back to the pre-relativistic notion of absolute space and the hypothetical pervasive luminiferous ether, once thought to be the medium through which electromagnetic waves propagated.

Lorentz symmetry is not merely a property of physical laws, but a manifestation of the structure of spacetime itself, with the invariant interval $\dd s^2 = -c^2 \dd t^2 + \dd x^2 + \dd y^2 + \dd z^2$ preserved under Lorentz transformations. This insight eliminated the need for an absolute space to serve as the arena wherein physical phenomena occur, and is at the core of \gls{SR}. \Gls{GR} extends this idea by incorporating local Lorentz invariance into a dynamical, curved spacetime framework. This four-dimensional relational ontology underlies both relativity and \gls{QFT}, where the symmetries of spacetime and of the dynamical laws are intimately connected. Spacetime, in this view, is a geometric structure whose symmetries define what we mean by \textit{space}, \textit{time}, and \textit{motion}.

Relativity withstood a century of experimental tests~\cite{laemmerzahl2005a, will2014a}, proving itself to be an extraordinarily robust framework for understanding the physical world; but so has quantum mechanics. These two pillars of modern physics seem fundamentally incompatible. 

For decades, there has been a theoretical effort to unify quantum mechanics and general relativity, the two fundamental theories of modern physics~\cite{stachel1999a, rovelli2002a, goenner2004a}. \Gls{QG} is one of the paths explored in this direction, based on attempts to quantise gravity. This endeavour is motivated by the success of \gls{QFT} in describing the fundamental interactions apart from gravity, which resists straightforward quantisation due to its unique geometric nature, and the non-renormalisability of perturbative approaches. 

The pursuit of a \gls{QG} theory raises deep questions about the very nature of spacetime itself. \textit{Is spacetime a fundamental entity?} \textit{Is it a smooth manifold upon which physics unfolds?} \textit{Or is it an emergent phenomenon arising from some more fundamental theory?} While \gls{GR} treats spacetime as a continuous fabric whose curvature encodes the notion of gravitation, built into \gls{QFT} is the idea of a fixed, smooth background on which quantum processes occur. Maybe these two descriptions, which excel in their respective domains of applicability, can point to a deeper theory that unifies them, whose effects become significant only at extremely high energies or small scales, commonly thought to be near the Planck energy scale, $\Epl = \sqrt{\hbar c^5 / G} \approx 1.22 \times 10^{28} \; \text{eV}$, or conversely the Planck length, $\ellpl = \sqrt{\hbar G / c^3} \approx 1.62 \times 10^{-35} \; \text{m}$. At such scales, spacetime might no longer be well described as a continuous arena but as a discrete, relational, or even algebraic entity. Instead, what is perceived as a continuum can actually contain substructures or be an emergent phenomenon, rather than a fundamental aspect of reality. These deep questions about the ontology of spacetime are discussed in detail in the philosophical literature~\cite{brown2005a, dieks2006a, dieks2008a, maudlin2012a}. 

Given the intrinsic link between Lorentz symmetry and the structure of spacetime, it is plausible that any modification to our understanding of spacetime at the quantum level could also impact Lorentz symmetry. Thus, questions about the fundamental nature of spacetime and Lorentz symmetry motivate the search for experimental signatures that could reveal deviations from exact Lorentz invariance, potentially shedding light on the underlying structure of spacetime at the quantum level. It is, however, important to emphasise that Lorentz invariance is \emph{not} a prerequisite for a theory of \gls{QG}, and that finding \gls{LIV} would not necessarily imply the existence of \gls{QG} effects. This path is, nevertheless, a promising avenue to explore the nature of spacetime and its symmetries.

\smallskip
The \gls{LHC} currently provides the highest energies achievable in terrestrial laboratories, reaching up to $100 \; \text{PeV}$ in the lab frame~\cite{bruening2004a}, which is still over ten orders of magnitude below the Planck energy. Fortunately, nature itself accelerates particles to far higher energies, exceeding $100 \; \text{EeV}$ ($1 \; \text{EeV} \equiv 10^{18} \; \text{eV}$), which is much closer to the Planck scale. Moreover, these particles traverse cosmological distances, allowing tiny effects to accumulate over time and distance, which can potentially lead to measurable deviations from standard physics. Furthermore, small changes in particle interactions may yield observable secondary signatures due to collective amplification effects during propagation. In the golden age of multi-messenger astrophysics, high-energy cosmic messengers are, therefore, one of the best probes of fundamental physics, including \gls{QG} phenomenology~\cite{addazi2022a, alvesbatista2025a}.

The messengers covered in this review are \gls{VHE} gamma rays with energies $E \gtrsim 100 \; \text{GeV}$, high-energy neutrinos with $E \gtrsim 100 \; \text{TeV}$, and \glspl{UHECR} with $E \gtrsim 1 \; \text{EeV}$ ($1 \; \text{EeV} \equiv 10^{18} \; \text{eV}$). These messengers are of particular interest for \gls{QG} phenomenology because they represent the most energetic particles routinely observed with present-day technology. To date, the most energetic neutrino detected has an energy exceeding $100 \; \text{PeV}$~\cite{km3net2025a}, while the highest-energy gamma ray observed has an energy of order $1 \; \text{PeV}$~\cite{lhaaso2021a}. Even more extreme are the highest-energy \glspl{CR} ever detected, with energies exceeding $0.1 \; \text{ZeV}$ ($1 \; \text{ZeV} \equiv 10^{21} \; \text{eV}$)~\cite{flyseye1995a, ta2023a}. 
Although these energies remain many orders of magnitude below the Planck scale, $\Epl = \sqrt{\hbar c^5 / G} \approx 1.22 \times 10^{28} \; \text{eV}$, where quantum-gravitational effects are commonly expected to become significant, they far exceed those achievable in terrestrial accelerators. For comparison, the \gls{LHC} reaches centre-of-mass energies of order $10^{13} \; \text{eV}$. High-energy cosmic messengers therefore provide a unique window onto physical regimes that are otherwise experimentally inaccessible.

% The messengers covered in this review are: high-energy gamma rays with energies $E \gtrsim 100 \; \text{GeV}$, high-energy neutrinos with $E \gtrsim 100 \; \text{TeV}$, and \glspl{UHECR} with $E \gtrsim 1 \; \text{EeV}$ ($1 \; \text{EeV} \equiv 10^{18} \; \text{eV}$). These messengers are particularly interesting for \gls{QG} phenomenology for various reasons, but especially because they are the most energetic particles routinely detected with present-day technology. For instance, the most energetic neutrino detected to date has an energy exceeding $100 \; \text{PeV}$~\cite{km3net2025a}, while the most energetic gamma ray detected has an energy around $1 \; \text{PeV}$~\cite{lhaaso2021a}. The highest-energy \glspl{CR} ever detected had an energy exceeding $0.1 \; \text{ZeV}$ ($1 \; \text{ZeV} \equiv 10^{21} \; \text{eV}$)~\cite{flyseye1995a, ta2023a}. These energies are still many orders of magnitude below the Planck scale ($\Epl = \sqrt{\hbar c^5 / G} \approx 1.22 \times 10^{28} \; \text{eV}$), where quantum-gravitational effects are commonly expected to be significant. Nevertheless, these energies are still much higher than those achievable in terrestrial accelerators, such as the \gls{LHC}, which reaches energies of about $10^{13} \; \text{eV}$ in the centre-of-mass frame. Therefore, \gls{HE} cosmic messengers provide a unique opportunity to probe physics at energy scales that are otherwise inaccessible.

\medskip
This review is intended for two communities: astrophysicists interested in fundamental physics, and \gls{QG} researchers interested in the real-world implications of their theories. For the former, I try to introduce the central ideas of \gls{QG} phenomenology in a concise yet pedagogical way, using familiar notation and keeping the mathematics as transparent as possible. For the latter, I give a brief overview of some astrophysical concepts I deem important, focusing on how astrophysical and instrumental uncertainties can influence the interpretation of observations.
Inevitably, several arguments are simplified. My intention is to give a general overview of the topic, and to make the connections between theory and observation clear without overwhelming the reader with technicalities, which can be found in some of the references cited.

Here I concisely summarise the state of the art in \gls{QG} searches with high-energy cosmic messengers. 
\refSec{sec:propagation} covers the main aspects of the propagation of these messengers through cosmic distances. From \refsec{sec:qg}, I start connecting the discussion to \gls{QG} phenomenology, presenting some frameworks and observables. \refSec{sec:constraints} is devoted to reviewing the main constraints on \gls{QG} obtained with high-energy cosmic messengers, followed by a critical discussion of the state of the art and limitations of these studies in \refsec{sec:discussion}. Finally, in \refsec{sec:outlook}, I will pragmatically discuss where we stand, and the prospects for actually identifying signatures of \gls{QG} with high-energy cosmic messengers in the near future.

\section{Canonical propagation of high-energy messengers}
\label{sec:propagation}

The power of high-energy particles to probe fundamental physics stems, to a large extent, from the cumulative effects that tiny deviations from standard physics can have over the vast distances they travel, from their sources to Earth. Therefore, it is crucial to understand the main processes affecting their propagation.

This section is not meant to be an exhaustive review of all propagation effects, but rather a brief summary of the main phenomena relevant for interpreting the observations and for probing new physics with cosmic messengers.
I first provide a concise overview of cosmological effects relevant for understanding propagation in \refsec{ssec:propagation:cosmology}. Then in sections~\ref{ssec:propagation:interactions} and~\ref{ssec:propagation:oscillations} I discuss phenomena such as scatterings, decays, and oscillations. Sections~\ref{ssec:propagation:bFields} and ~\ref{ssec:propagation:gFields} focus on the effects of magnetic and gravitational fields on the propagation of these messengers. Finally, in \refsec{ssec:propagation:simulations} I briefly present some numerical tools commonly used to model the propagation of high-energy messengers.

%%%%%%%%%%%%%%%%%%%%%%%%%%%%%%%%%%%%%%%%%%%%%%%%%%%%%%%%%%%%%%%%%%%%%%%%%%%%%%%
%%%%%%%%%%%%%%%%%%%%%%%%%%%%%%%%%%%%%%%%%%%%%%%%%%%%%%%%%%%%%%%%%%%%%%%%%%%%%%%
\subsection{Cosmological effects}
\label{ssec:propagation:cosmology}

In an expanding universe, the rate of expansion at a given redshift $z$ is described by the Hubble parameter $H(z)$, which, in the standard \gls{LCDM} cosmological model, is given by
\begin{equation}
	H^{2}(z) = H_{0}^{2} \left[ \Omega_\text{r} (1+z)^{4} + \Omega_\text{m} (1+z)^{3} + \Omega_\text{k} (1+z)^{2} + \Omega_{\Lambda} \right] \,,
	\label{eq:HubbleParameter}
\end{equation}
where $H_{0}$ is the present-day Hubble constant, and $\Omega_{i}$ are the fractional energy densities of radiation ($\Omega_\text{r}$), matter ($\Omega_\text{m}$), spatial curvature ($\Omega_\text{k}$), and dark energy ($\Omega_{\Lambda}$). These components satisfy the relation $\sum_i \Omega_i = 1$. In the concordance \gls{LCDM} model, the curvature contribution vanishes ($\Omega_{k} = 0$).

Equation~\ref{eq:HubbleParameter} determines how the expansion rate evolves with redshift, linking cosmic time and redshift, as follows:
\begin{equation}
	\deriv{t}{z} = - \dfrac{1}{1+z} \, \dfrac{1}{H(z)} \,.
	\label{eq:dtdz}
\end{equation}

%%%%%%%%%%%%%%%%%%%%%%%%%%%%%%%%%%%%%%%%%%%%%%%%%%%%%%%%%%%%%%%%%%%%%%%%%%%%%%%
%%%%%%%%%%%%%%%%%%%%%%%%%%%%%%%%%%%%%%%%%%%%%%%%%%%%%%%%%%%%%%%%%%%%%%%%%%%%%%%
\subsection{Scatterings and decays}
\label{ssec:propagation:interactions}

High-energy cosmic messengers may decay or scatter off ambient background fields during their propagation. This alters the information they carry and leaves observable signatures that encode the interactions they underwent. Two main classes of processes govern these effects: decays and scatterings.

\medskip
A \emph{decay} process of the form
\begin{equation*}
	X_0^\text{(i)}  \to X_1^\text{(f)} + \dots + X_n^\text{(f)} 
\end{equation*}
is characterised by its intrinsic decay time, $\tau$. A decay channel is kinematically allowed if its decay width is non-zero and if the centre-of-mass energy squared exceeds
\begin{equation}
	s_{\text{min}} = \left[ \sum\limits_{j=1}^n \, m_j^\text{(f)} c^2 \right]^2 \,,
	\label{eq:sMin}
\end{equation}
where $m_j^\text{(f)}$ denotes the mass of the $j$-th final-state particle. Here, $s$ is the Mandelstam variable representing the square of the total energy in the centre-of-mass frame.

\medskip
Consider an interaction process involving two particles in the initial state, labelled `$X_j^\text{(i)}$', resulting in a final state composed of $n$ particles, labelled `$X_j^\text{(f)}$`. A generic reaction of this type can be written as:
\begin{equation*}
	X_1^\text{(i)} + X_2^\text{(i)} \to X_1^\text{(f)} + \dots + X_n^\text{(f)} \,.
\end{equation*}
Its rate of occurrence depends on the type of target particle ($X_2^\text{(i)}$) and the specific astrophysical environment where the messenger ($X_1^\text{(i)}$) is propagating.

Over cosmological scales, the most relevant targets for interactions are photons, which pervade the whole universe. For instance, the \gls{CMB}~\cite{penzias1965a} is omnipresent and affects the propagation of \gls{HE} messengers at specific energy ranges. The integrated radiation field resulting from structure formation processes -- the \acrfull{EBL}~\cite{partridge1967a, puget1996a, hauser1998a} -- also plays a central role in the propagation, together with the \gls{CRB}~\cite{bridle1967a,clark1970a}. On Galactic scales, the \gls{ISRF}~\cite{habing1968a, mathis1983a} can be important. 

Hadronic backgrounds are overall negligible on cosmological scales, especially in the intergalactic medium, but they do matter within structures. For instance, in the Milky Way the existence of pervasive interstellar gas has been known since the last century~\cite{hartmann1904a, heger1919a, stromgren1939a}. In galaxy clusters, this can also be relevant for the propagation of high-energy messengers~\cite{meekins1971a, fang2016a, hussain2021a, hussain2023a}. There is also a pervasive neutrino background, the \gls{CNuB}~\cite{weinberg1962a}, which may be important for the propagation of extremely energetic neutrinos and photons~\cite{seckel1998a, murase2012b, dimarco2026a}.

In what follows, I will concentrate on the case of target photons, i.e., on processes of the type:
\begin{equation*}
	X^\text{(i)} + \gamma_\text{bg}  \to X_1^\text{(f)} + \dots + X_n^\text{(f)} \,.
\end{equation*}

The characteristic length ($\lambda$) for the interaction of a particle of energy $E$ and speed $\beta c$, with a background distribution of isotropic photons with spectral number density $\tfrac{\dd n(\varepsilon)}{\dd \varepsilon}$, for an energy $\varepsilon$, is given by~\cite{addazi2022a}
\begin{equation}
	\lambda(E) = 8\beta E^2 \left[\, \integral{\varepsilon_{\text{min}}(E)}{\varepsilon_{\text{max}}}  
	\integral{s_{\text{min}}}{s_{\text{max}}(E, \varepsilon)} 
	\dd \varepsilon \, \dd s \; \dfrac{1}{\varepsilon^2}  \dfrac{\dd n (\varepsilon)}{\dd \varepsilon} (s - m^2 c^4) \,  \sigma(s) \, \right]^{-1}  \,,	
	\label{eq:mfp}
\end{equation}
wherein  $\sigma(s)$ is the cross section, $m$ is the mass of the particle, and $s$ is the Mandelstam variable representing the square of the total energy in the centre-of-mass frame,
\begin{equation}
	s(E, \varepsilon, \theta) = m^2 c^4 +  2 \varepsilon E (1 - \beta \cos\theta) \,.
	\label{eq:sMandelstam}
\end{equation}

Note that \refeq{eq:mfp} is usually calculated at specific redshifts ($z$), such that the time evolution of the background photon fields ought to be written as $\tfrac{\dd n(\varepsilon)}{\dd \varepsilon} = \tfrac{\dd n(\varepsilon, z)}{\dd \varepsilon}$, for generality, thus implying $\lambda(E) = \lambda(E, z)$.

The limits of the integral over $s$ depend on the specific interaction considered. The lower limit, $s_\text{min}$, is determined by kinematics. Under Lorentz symmetry, the threshold corresponds to the configuration in which the outgoing particles are parallel to each other. In this case, the invariant satisfies $s^\text{(i)} = s_\text{min}$, following the definition of \refeq{eq:sMin}.
Naturally, the initial state must allow for this configuration. For fixed incoming energies, this occurs when the initial particles are anti-parallel to each other, i.e., for head-on collisions ($\theta =  180^\circ$). This gives the upper limit of integration of the inner integral of \refeq{eq:mfp}, $s_\text{max}$:
\begin{equation}
	s_{\text{max}}(E, \varepsilon) = m^2 c^4 + 2 \varepsilon E (1 + \beta) \,.
	\label{eq:sMax}
\end{equation}

%%%%%%%%%%%%%%%%%%%%%%%%%%%%%%%%%%%%%%%%%%%%%%%%%%%%%%%%%%%%%%%%%%%%%%%%%%%%%%%
\subsubsection{Photons}
\label{sssec:propagation:interactions:photons}

High-energy photons can interact with background photon fields producing electron-positron pairs:
\begin{equation}
	\gamma + \gamma_\text{bg} \to e^{+} + e^{-} \,,
\end{equation}
where $\gamma_\text{bg}$ represents a background photon. This process is kinematically allowed if the centre-of-mass energy exceeds the threshold $s_\text{min} = 4 m_e^2 c^4$, where $m_e$ is the electron mass. It is by far the most relevant interaction channel for high-energy photons propagating over cosmological distances, due to its relatively low energy threshold and high cross section, which enables efficient interactions with the \gls{CMB} and \gls{EBL}~\cite{nikishov1962a, jelley1966b, gould1966a}.

Other possible channels include the production of muon or tau pairs of charged leptons~\cite{bjorken1959a, krass1965a, arteagaromero1971a, terazawa1973a}, hadronic pairs~\cite{arteagaromero1971a, brodsky1971a, terazawa1973a} (e.g., $\pi^{+} + \pi^{-}$), or other particles (e.g., $q + \bar{q}$). A higher-order \gls{QED} process is double pair production~\cite{cheng1970a, brown1973a}, $\gamma + \gamma_\text{bg} \to e^{+} + e^{-} + e^{+} + e^{-}$, which becomes relevant at ultra-high energies, although generally subdominant with respect to the Breit-Wheeler channel.

\bigskip
The propagation of photons over cosmological distances is affected by their interactions with background photons, as described in \refsec{ssec:propagation:interactions}, being Breit-Wheeler pair production the dominant process. For an object located at a distance $L_\text{src}$, corresponding to a redshift $z_{\text{src}}$, emitting photons with energy $E_{\text{src}}$, the observed flux at Earth, $\Phi_{\text{obs}}(E)$, relates to the emitted flux, $\Phi_{\text{src}}(E_{\text{src}})$, through an exponential attenuation factor:
\begin{equation}
	\Phi_{\text{obs}}(E) = \Phi_{\text{src}}(E_{\text{src}})\, \exp\left[-\tau_\text{PP}(E_\text{src}, z_{\text{src}})\right] \,,
	\label{eq:fluxObserved}
\end{equation}
wherein $\tau_\text{PP}(E_\text{src}, z_\text{src})$ denotes the \emph{optical depth} for pair production, labelled by the subscript `PP', defined as the distance-integrated inverse mean free path ($\lambda_\text{PP}^{-1}$; see \refeq{eq:mfp}):
\begin{equation}
	\tau_{\text{PP}}(E_\text{src}, z_\text{src}) = \integral{0}{z_\text{src}} \dd z \; \dfrac{c}{\lambda_\text{PP} (E(z), z)} \left| \deriv{t}{z} \right| \,,
	\label{eq:opticalDepth}
\end{equation}
where $\dd t / \dd z$ is given by \refeq{eq:dtdz}. Note that the energy at emission ($E_\text{src}$) and at observation ($E$) are related as: $E(z) = E_\text{obs} (1 + z)$.  In this notation $\Phi_\text{src}(E_\text{src})$ shall be interpreted as the flux that would be observed at Earth in the absence of absorption, evaluated at the emitted energy $E_\text{src}$.

%%%%%%%%%%%%%%%%%%%%%%%%%%%%%%%%%%%%%%%%%%%%%%%%%%%%%%%%%%%%%%%%%%%%%%%%%%%%%%%
\subsubsection{Electrons}
\label{sssec:propagation:interactions:electrons}

An important process in astrophysical environments involving high-energy electrons is inverse Compton scattering~\cite{compton1923a,hayakawa1966a}, 
\begin{equation}
	e^{\pm} + \gamma_\text{bg} \to e^{\pm} + \gamma \,.
\end{equation} 
This process efficiently transfers energy from high-energy electrons to low-energy background photons predominantly from the \gls{CMB} at sub-EeV energies, and the \gls{CRB} above.

Higher-order processes that can at times provide small but non-negligible contributions include triplet pair production~\cite{davies1954a, motz1969a} ($e^{\pm} + \gamma_\text{bg} \to e^{\pm} + e^{+} + e^{-}$), which is relevant for \gls{UHE} particle propagation~\cite{bonometto1972a, bonometto1974a}, and electroproduction of muon pairs, $e^{\pm} + \gamma_\text{bg} \to e^{\pm} + \mu^+ + \mu^-$.

%%%%%%%%%%%%%%%%%%%%%%%%%%%%%%%%%%%%%%%%%%%%%%%%%%%%%%%%%%%%%%%%%%%%%%%%%%%%%%%
\subsubsection{Cosmic-ray nuclei}
\label{sssec:propagation:interactions:crs}

High-energy cosmic-ray nuclei can interact with background photon fields through various processes. This process can be generally represented as $\nucleus{Z}{A}{X} + \gamma_\text{bg} \to \dots$, where $A$ is the atomic mass of the \gls{CR} nucleus, and $Z$ its atomic number. The most relevant interactions for the propagation of \glspl{UHECR} are listed below.

\myParagraph{Bethe-Heitler pair production} In this process, high-energy nuclei interact with background photons to produce electron-positron pairs~\cite{bethe1934a}:
\begin{equation}
	\nucleus{Z}{A}{X} + \gamma_\text{bg} \to \nucleus{Z}{A}{X} + e^{+} + e^{-} \,.
\end{equation}
Although this process has a lower energy threshold compared to photoproduction of mesons and photodisintegration, its energy loss per interaction is relatively small. Nevertheless, it can contribute significantly to the overall energy loss of \glspl{UHECR} over cosmological distances~\cite{blumenthal1970b, chodorowski1992a}.

\myParagraph{Photoproduction of mesons} This process occurs at the level of individual nucleons within the nucleus, leading to the production of mesons, primarily pions:
\begin{equation}
	p + \gamma_\text{bg} \to \,
	\begin{cases}
		p + \pi^{0} \,, \\
		n + \pi^{+} \,,
	\end{cases}	
	\quad\quad\text{and} \quad\quad
		n + \gamma_\text{bg} \to \,
	\begin{cases}
		p + \pi^{-} \,, \\
		n + \pi^{0} \,.
	\end{cases}	
\end{equation}
For \gls{UHE} protons interacting with \gls{CMB} photons, this process gives rise to a significant suppression in the cosmic-ray spectrum at the highest energies, above $\sim 50 \; \text{EeV}$ --- the so-called \gls{GZK} cut-off~\cite{greisen1966a, zatsepin1966a}. In the case of nuclei, screening effects lead to a reduction in the effective cross section compared to free nucleons, which can be important for modelling the propagation of nuclei, as discussed in refs.~\cite{karakula1993a, morejon2019a}.

The threshold energy for this process can be derived from \refeq{eq:sMandelstam}, yielding:
\begin{equation}
	E_{\text{thr}} = \dfrac{(m_{n} + m_{\pi})^{2}c^4 - m_{p}^{2}c^4}{4 \varepsilon} \,,
\end{equation}
wherein $\varepsilon$ denotes the energy of the \gls{CMB} photon in the lab frame, and $m_p$, $m_n$ and $m_\pi$ are the proton, neutron, and pion masses, respectively. For the channel with neutral pion production, the mass of the neutron must be replaced by that of the proton. For typical \gls{CMB} photons with energies $1 \; \mu\text{eV} \lesssim \varepsilon \lesssim 1 \; \text{meV}$, the threshold energy is $E_{\text{thr}} \approx 50$--$100 \; \text{EeV}$, consistent with the observed suppression in the \gls{UHECR} spectrum~\cite{hires2008a, auger2008a}.  

\myParagraph{Photodisintegration} This process involves the interaction of high-energy nuclei with background photons, leading to the ejection of one or more nucleons from the nucleus~\cite{stecker1969a}:
\begin{equation}
	\nucleus{Z}{A}{X} + \gamma_\text{bg} \to
	\begin{cases}
		\nucleus{Z-1}{A-1}{X} + p \,, \\
		\nucleus{Z}{A-1}{X} + n \,, \\
		\nucleus{Z-2}{A-4}{X} + \nucleus{2}{4}{He} \,, \\
		\nucleus{Z^\prime}{A^\prime}{X} + \ldots \,.
	\end{cases}
\end{equation}
This process is particularly relevant for heavy nuclei, such as iron, and leads to a gradual reduction of the mass number of the cosmic-ray nucleus as it propagates through space~\cite{stecker1969a, puget1976a}. 

In the ultra-high-energy regime, the cross section is dominated by the giant dipole resonance at $\varepsilon' \lesssim 50 \; \text{MeV}$ and by quasi-deuteron processes for $50 \lesssim \varepsilon' / \text{MeV} \lesssim 150$, while baryon resonances appear at $\varepsilon' \gtrsim 150 \; \text{MeV}$. Note that here $\varepsilon^\prime$ refers to the photon energy in the rest frame of the nucleus. The threshold for photodisintegration depends on the binding energy required to remove nucleons, and nuclear recoil is usually neglected, as $\varepsilon'$ is much smaller than the nuclear mass. The uncertainties in cross sections are significant, affecting the interpretation of \gls{UHECR} data~\cite{alvesbatista2015d, boncioli2017a, soriano2018a} and the production of secondary messengers~\cite{alvesbatista2019c}.

%%%%%%%%%%%%%%%%%%%%%%%%%%%%%%%%%%%%%%%%%%%%%%%%%%%%%%%%%%%%%%%%%%%%%%%%%%%%%%%
\subsubsection{Neutrinos}
\label{sssec:propagation:interactions:neutrinos}

Neutrino interactions with photons are extremely suppressed within the \gls{SM}. Direct neutrino--photon scattering like
\begin{equation}
	\nu_\ell + \gamma \to \nu_\ell + \gamma \,,
\end{equation}
where $\ell = \{ e, \mu, \tau \}$, virtually vanishes at tree level, and proceeds only through higher-order loop diagrams involving charged leptons and $W^\pm$ bosons. Another possibility is the production of a charged lepton and a $W$ boson,
\begin{equation}
	\nu_\ell + \gamma \to \ell + W \,,
\end{equation}
which becomes kinematically allowed only above an extraordinarily high threshold in the centre-of-mass frame:
\begin{equation}
	E_\text{thr} \simeq \dfrac{(m_W + m_\ell)^2 c^4}{4 \varepsilon}  \,.
\end{equation}
This is the case of extremely energetic neutrinos interacting with the \gls{CMB}~\cite{dicus1993a, abbasabadi1998a, seckel1998a, abbasabadi2001a}. 

Neutrino--neutrino interactions can lead to the attenuation of extremely energetic neutrinos propagating through the \gls{CNuB}. 
The most important processes of this kind include
\begin{equation}
	\begin{aligned}
		\nu_\ell + \nu_\ell             &\to \nu_\ell + \nu_\ell ,\\
		\nu_\ell + \nu_{\ell'}          &\to \nu_\ell + \nu_{\ell'} ,\\
		\nu_\ell + \bar{\nu}_{\ell'}    &\to \nu_\ell + \bar{\nu}_{\ell'} ,\\
		\nu_\ell + \bar{\nu}_\ell       &\to \ell^+ + \ell^- ,\\
		\nu_\ell + \bar{\nu}_\ell       &\to f + \bar{f} ,\\
		\nu_\ell + \bar{\nu}_\ell       &\to W^+ + W^- ,\\
		\nu_\ell + \bar{\nu}_\ell       &\to Z + Z .
	\end{aligned}
	\label{eq:nuInteractions}
\end{equation}
These processes have very low cross sections~\cite{bahcall1964b}, but they can become important for the propagation of neutrinos from high-redshift sources~\cite{yoshida1994a}.

%%%%%%%%%%%%%%%%%%%%%%%%%%%%%%%%%%%%%%%%%%%%%%%%%%%%%%%%%%%%%%%%%%%%%%%%%%%%%%%
%%%%%%%%%%%%%%%%%%%%%%%%%%%%%%%%%%%%%%%%%%%%%%%%%%%%%%%%%%%%%%%%%%%%%%%%%%%%%%%
\subsection{Oscillations}
\label{ssec:propagation:oscillations}

The phenomenon of oscillations arises when particles can exist in different `flavours' that are superpositions of propagation eigenstates. The most important example is neutrino flavour oscillations, which occur because flavour eigenstates are superpositions of mass eigenstates. 

% Oscillations can also occur in the presence of external fields, such as magnetic fields, which can induce transitions between photons and axion-like particles~\cite{deangelis2007a, simet2008a}.

Over cosmological baselines, flavour change in the universe is governed by the usual three-flavour framework, but with the additional consideration that the oscillation phase changes with redshift due to the adiabatic expansion of the universe. Let $\ket{\nu_\alpha} = \sum_i U_{\alpha i} \ket{\nu_i}$ be a flavour eigenstate, wherein $U$ is oscillation matrix --- the \gls{PMNS} matrix~\cite{pontecorvo1958a, maki1962a} for neutrinos. The vacuum transition probability from a flavour eigenstate $\alpha$ to a flavour eigenstate $\beta$ is:
\begin{equation}
	P_{\alpha\beta} = \delta_{\alpha\beta} 
	- 4 \sum\limits_{i > j} \Re\left[ U_{\alpha i} U_{\beta i}^{*} U_{\alpha j}^{*} U_{\beta j} \right] \sin^{2}\left( \dfrac{\phi_{ij}}{2} \right) 
	+ 2 \sum\limits_{i > j} \Im\left[ U_{\alpha i} U_{\beta i}^{*} U_{\alpha j}^{*} U_{\beta j} \right] \sin\left( \phi_{ij} \right) \,.
	\label{eq:neutrinoTransitionProb}
\end{equation}
In a spatially-flat non-expanding universe, the phase $\phi_{ij}$ is  given by
\begin{equation}
	\phi_{ij} = \dfrac{1}{2\hbar c} \, \dfrac{\Delta m^2_{ij} c^4}{E} L \approx 7.8 \times 10^{13} \, \left(\dfrac{\Delta m_{ij}^2}{\text{eV}^2}\right) \, \left(\dfrac{L}{\text{Mpc}}\right) \, \left(\dfrac{E}{\text{PeV}}\right)^{-1} \,,
	\label{eq:neutrinoPhaseFlat}
\end{equation}
where $\Delta m^2_{ij} = m_i^2 - m_j^2$ represents the mass-squared difference between mass eigenstates $i$ and $j$, and $L$ is the propagation distance, for a neutrino with energy $E$, as measured today. However, the universe is expanding, such that the neutrino energy redshifts as $E \propto (1+z)$. This modifies the flavour transition probability, in particular the oscillation phase. To leading order in $m^2 c^4/E^2$, for a neutrino emitted at redshift $z$ and observed today with energy $E$, the phase becomes:
\begin{equation}
	\phi_{ij}(z) \simeq \dfrac{1}{2\hbar c} \dfrac{\Delta m^{2}_{ij} c^4}{E}
	\integral{0}{z} \dfrac{1}{(1+z^\prime)^{2} \, H(z^\prime)} \; \dd z^\prime  \, ,
	\label{eq:neutrinoPhaseFLRW}
\end{equation}
where $H(z)$ is given by \refeq{eq:HubbleParameter}. At small redshifts $(z \ll 1)$, this integral reduces to $L / c$, recovering the flat-spacetime phase given by \refeq{eq:neutrinoPhaseFlat}.
% At large \(z\), the integral saturates, reflecting the fact that as the Universe expands, the neutrino’s physical momentum redshifts as \(p(z) = p_{0}(1+z)\), slowing further phase accumulation \cite{Koutsoumbas2019,PDGcosmo}.

\refEq{eq:neutrinoPhaseFLRW} points to the fact that the oscillation probability is redshift-dependent. Each mass eigenstate ($\ket{\nu_i}$) propagates with a slightly different group velocity ($\frac{v_i}{c} \simeq  1 - \frac{m_i^2 c^4}{2 E^2}$), leading to a gradual spatial separation of their respective wave packets. Coherence is lost once this separation exceeds the intrinsic spatial width ($\sigma_x$) determined by production or detection. This corresponds to a coherence length of~\cite{giunti1998a, giunti2004a}
\begin{equation}
	L_{\text{coh}, ij} \simeq 4 \sqrt{2} \, \sigma_x \, \dfrac{E^2}{|\Delta m_{ij}^{2} c^4|}  \, ,
\end{equation}
beyond which the interference terms in the transition probability (see \refeq{eq:neutrinoTransitionProb}) are exponentially suppressed. Note that this relation assumes Gaussian wave packets~\cite{giunti1998a, giunti2004a}; more sophisticated quantum field theory treatments yield similar scalings with additional process-dependent factors (see, e.g., refs.~\cite{beuthe2003a, akhmedov2009a}).

After cosmological propagation and complete decoherence, the flavour composition of the neutrino flux detected at Earth depends linearly on the source composition through the averaged transition matrix,
\begin{equation}
	\overline{P}_{\alpha\beta} = \sum_{i} |U_{\alpha i}|^{2} |U_{\beta i}|^{2} \, ,
\end{equation}
which follows from the unitarity of the \gls{PMNS} matrix. The flavour fractions measured at Earth are thus given by
\begin{equation}
	f_{\alpha}^{\oplus} = \sum_{\beta} \overline{P}_{\alpha\beta} \, f_{\beta}^{\text{src}} \, ,
\end{equation}
where $f_{\beta}^{\text{src}}$ represents the fractional contribution of each flavour at production. 
For typical astrophysical sources, neutrinos are produced primarily via the mechanisms shown in \reftab{tab:neutrinoFlavourFrac}.

\begin{table}[ht]
	\centering
	\caption{Neutrino flavour compositions at the source for different production mechanisms. Note that these values are only approximate, considering standard neutrino oscillations parameters~\cite{esteban2024a}.}
	\begin{tabular}{ccc}
		\toprule
		mechanism & $f^\text{src}$ & $f^\oplus$  \\
		\midrule
		pion decay & $1:2:0$ & $0.33:0.33:0.33$ \\
		muon damping & $0:1:0$ & $0.25:0.37:0.38$ \\
		neutron $\beta$-decay & $1:0:0$ & $0.55:0.23:0.22$ \\
		\bottomrule
	\end{tabular}
	\label{tab:neutrinoFlavourFrac}
\end{table}

%%%%%%%%%%%%%%%%%%%%%%%%%%%%%%%%%%%%%%%%%%%%%%%%%%%%%%%%%%%%%%%%%%%%%%%%%%%%%%%
%%%%%%%%%%%%%%%%%%%%%%%%%%%%%%%%%%%%%%%%%%%%%%%%%%%%%%%%%%%%%%%%%%%%%%%%%%%%%%%
\subsection{Effects of magnetic fields}
\label{ssec:propagation:bFields}

High-energy charged particles are deflected by magnetic fields during their propagation. For an ultrarelativistic particle of charge $q$, which can be a \gls{CR}, for example, the typical angular deflection ($\Delta \theta_B$) after travelling a distance $L_\text{src}$ is~\cite{bhattacharjee2000a}:
\begin{equation}
	\Delta \theta_{B, \text{CR}} \simeq
	\begin{cases}
		qc \dfrac{B \sqrt{L_\text{src} L_B}}{E} = 
			0.5^{\circ} \, Z \left( \dfrac{B}{10^{-15} \; \text{T}} \right)
			\left( \dfrac{E}{100 \; \text{EeV}} \right)^{-1} \left( \dfrac{L_\text{src}}{100 \; \text{Mpc}} \right)^{\frac{1}{2}} \left( \dfrac{L_B}{1 \; \text{Mpc}} \right)^{\frac{1}{2}} \; 
		& \text{if} \;\; L_\text{src} \gg L_B \,,  \\[12pt]
		qc \dfrac{B L_\text{src}}{E} = 
			5.3^{\circ} \, Z \left( \dfrac{B}{10^{-15} \; \text{T}} \right) \left( \dfrac{E}{100 \; \text{EeV}} \right)^{-1} \left( \dfrac{L_\text{src}}{100 \; \text{Mpc}} \right) \; 
		& \text{if} \;\; L_\text{src} \ll L_B  \,,
	\end{cases}
	\label{eq:dThetaB_CR}
\end{equation}
where $B$ is the strength of the magnetic field perpendicular to the particle's trajectory, and $L_B$ is its characteristic coherence length. Here $Z$ is the atomic number of the charged particle, such that the charge is $q = Z e$, with $e$ being the elementary charge.
\refEq{eq:dThetaB_CR} implies that the magnetically-induced time delays ($\Delta t_B$) are~\cite{bhattacharjee2000a}
\begin{equation}
	\Delta t_{B, \text{CR}} \approx 
	\begin{cases}
		q^2 c \, \dfrac{B^2 \, L_\text{src}^2 L_B}{18 E^2} 
			= 10^{6} \, Z^{2} \left( \dfrac{B}{10^{-15} \; \text{T}} \right)^{2} \left( \dfrac{E}{100 \; \text{EeV}} \right)^{-2} \left( \dfrac{L_\text{src}}{100 \; \text{Mpc}} \right)^{2} \left( \dfrac{L_{B}}{1 \; \text{Mpc}} \right)  \; \text{yr} 	\;
		& \text{if} \;\; L_\text{src} \gg L_B \,,  \\[12pt]
		q^2 c \, \dfrac{B^2 \, L_\text{src}^3}{24 E^2}  
			= 4200 \, Z^{2} \left( \dfrac{B}{10^{-15} \; \text{T}} \right)^{2} \left( \dfrac{E}{100 \; \text{EeV}} \right)^{-2} \left( \dfrac{L_\text{src}}{100 \; \text{Mpc}} \right)^{3}  \; \text{yr} \;
		& \text{if} \;\; L_\text{src} \ll L_B  \,.
	\end{cases}
	\label{eq:dtB_CR}
\end{equation}

The propagation of \glspl{CR} in magnetised environments is actually much more complex than what is captured by eqs.~\ref{eq:dThetaB_CR} and~\ref{eq:dtB_CR}, due to interactions and the inhomogeneous nature of magnetic fields within distances probed by \glspl{UHECR}.

In the case of gamma rays, which are electrically neutral, $\Delta \theta_B$ is relevant only if the photons produce electromagnetic cascades during propagation (see secs.~\ref{sssec:propagation:interactions:photons} and \ref{sssec:propagation:interactions:electrons}), with the subsequent regeneration of photons due to inverse Compton scattering. In this case, the magnetic field affects the charged components of the cascade (electrons and positrons), which in turn affect the subsequent propagation of the photons produced. At energies between roughly $10 \; \text{GeV}$ and $100 \; \text{TeV}$, where gamma rays interact primarily with the \gls{EBL} and electrons with the \gls{CMB}, if $z_\text{src}$ denotes the redshift corresponding to the source distance $L_\text{src}$, the typical angular signature expected to be observed at Earth is~\cite{neronov2009a}:
\begin{equation}
	\Delta \theta_{B, \gamma} \simeq
	\begin{cases}
		\dfrac{0.01^\circ}{(1+z_\text{src})^{\frac{1}{2}}} \, \left( \dfrac{\tau_{\theta}}{10} \right)^{-1} \left( \dfrac{E}{1 \; \text{TeV}} \right)^{-\frac{3}{4}} \left( \dfrac{B}{10^{-18} \; \text{T}} \right) \left( \dfrac{L_{B}}{1 \; \text{kpc}} \right)^{\frac{1}{2}} 
			& \;\; \text{if} \;\; \dfrac{L_{B}}{1 + z_\text{src}} \ll \lambda_\text{IC}\,, \\[12pt]
		\dfrac{0.05^\circ}{(1+z_\text{src})^{2}} \, \left( \dfrac{\tau_{\theta}}{10} \right)^{-1} \left( \dfrac{E}{1 \; \text{TeV}} \right)^{-1} \left( \dfrac{B}{10^{-18} \; \text{T}} \right) 
			& \;\; \text{if} \;\; \dfrac{L_{B}}{1 + z_\text{src}} \gg \lambda_\text{IC}\,,
	\end{cases}
	\label{eq:dThetaB_gamma}
\end{equation}
wherein $E$ refers to the energy of the \textit{observed} gamma ray, and $\tau_\theta$ is the ratio between the angular diameter distance and the source to the mean free path for pair production. Two regimes are identified, depending on the relation between the coherence length of the magnetic field ($L_B$) and the mean free path for inverse Compton scattering at the redshift of interest ($\lambda_\text{IC}$). The corresponding time delays are~\cite{neronov2009a}:
\begin{equation}
	\Delta t_{B, \gamma} \simeq 
    \begin{cases}
		1.0 \times 10^{4} \, \dfrac{\kappa \left(1 - \tau_\theta^{-1}\right)}{(1 + z_\text{src})^{2}} \, \left( \dfrac{E}{1 \; \text{TeV}} \right)^{-2} \left( \dfrac{B}{10^{-21}\; \text{T}} \right)^{2} \left( \dfrac{L_{B}}{1 \; \text{kpc}} \right) \; \text{s} & \;\; \text{if} \;\; \dfrac{L_{B}}{1 + z_\text{src}} \ll \lambda_\text{ IC}\,, \\[12pt]
		2.2 \times 10^{5} \, \dfrac{\kappa \left(1 - \tau_\theta^{-1}\right)}{(1 + z_\text{src})^{5}} \, \left( \dfrac{E}{1 \; \text{TeV}} \right)^{-\frac{5}{2}} \left( \dfrac{B}{10^{-21} \; \text{T}} \right)^{2} \; \text{s} & \;\; \text{if} \;\;\dfrac{L_{B}}{1 + z_\text{src}} \gg \lambda_\text{IC}\,, 
    \end{cases}
    \label{eq:dtB_gamma}
\end{equation}
where $\kappa$ is a factor of order unity that captures uncertainties in the \gls{EBL} model. Here the energy $E$ refers to the energy of the \textit{observed} gamma ray, which may or may not be the primary gamma ray that left the source. Note that $B$ and $L_B$ in these equations are the corresponding values at present time ($z=0$).

On Galactic scales, these very same cascade processes happen to PeV gamma rays, which interact with the \gls{CMB}, as well as with the \gls{ISRF}~\cite{lipari2018a, dimarco2025a}, ultimately leading to time delays. 

Equations~\ref{eq:dThetaB_gamma} and \ref{eq:dtB_gamma} assume that pair production occurs much closer to the source than to the observer, which is valid for sources at cosmological distances. Moreover, these equations were derived (see \citeref{neronov2009a} for details) presuming only one generation of cascade photons, which is not an adequate simplification if the sources have very hard spectra, and if their emission spectrum extends to very high energies (above $100 \; \text{TeV}$). Nevertheless, the equations do capture the main dependencies of the angular deflections and time delays on the relevant parameters, and provide adequate estimates for analysing observational data of gamma-ray observatories like Fermi-LAT and \glspl{IACT}.

Within the \gls{SM}, neutrinos are not affected by magnetic fields. However, magnetically-induced time delays can also affect neutrinos if they are the by-product of processes involving charged particles, which is usually the case.

%%%%%%%%%%%%%%%%%%%%%%%%%%%%%%%%%%%%%%%%%%%%%%%%%%%%%%%%%%%%%%%%%%%%%%%%%%%%%%%
%%%%%%%%%%%%%%%%%%%%%%%%%%%%%%%%%%%%%%%%%%%%%%%%%%%%%%%%%%%%%%%%%%%%%%%%%%%%%%%
\subsection{Effects of gravitational fields}
\label{ssec:propagation:gFields}

The gravitational time delay ($\Delta t_G$) is caused by the presence of massive objects along the line of sight between the source and the observer. Suppose that in the observer's frame, the source of the particles is located at a distance $L_\text{src}$ from Earth, and the object of mass $M$ is at a distance $R_\text{obj}$. If an ultrarelativistic particle passes at a distance $r$ from this object, the gravitational time delay can be approximated as~\cite{shapiro1964a}:
\begin{equation}
	\Delta t_G \approx \dfrac{2 G M}{c^3} \ln \left(\dfrac{4 L_\text{src} R_\text{obj}}{r^2}\right) \,.
	\label{eq:dtGrav}
\end{equation}
Note that this equation is the leading-order post-newtonian result. It is valid only in the weak-field limit, and assumes a static, spherically symmetric mass distribution and a Schwarzschild metric. It does not hold if the massive object is too close to either the source or the Earth. This result is very different in the case of strong gravitational fields, where strong lensing can occur.

%%%%%%%%%%%%%%%%%%%%%%%%%%%%%%%%%%%%%%%%%%%%%%%%%%%%%%%%%%%%%%%%%%%%%%%%%%%%%%%
%%%%%%%%%%%%%%%%%%%%%%%%%%%%%%%%%%%%%%%%%%%%%%%%%%%%%%%%%%%%%%%%%%%%%%%%%%%%%%%
\subsection{Simulating the propagation}
\label{ssec:propagation:simulations}

Equations~\ref{eq:dThetaB_CR}--\ref{eq:dtB_gamma} have a limited domain of validity. They provide only approximate descriptions that neglect the stochastic nature of particle transport and the inherent non-linearity of some relevant processes. To obtain accurate predictions for the propagation of high-energy cosmic messengers --- particularly when searching for subtle signatures of new physics --- one must resort to Monte Carlo simulations. These allow for a self-consistent treatment of relevant interactions, magnetic deflections, and gravitational effects. This type of approach is essential when modelling complex astrophysical environments or when studying the joint behaviour of multiple messengers simultaneously.

For the transport of gamma rays in the GeV--PeV range, where electromagnetic cascades and magnetic fields play a significant role, several dedicated Monte Carlo codes are available. CRPropa~\cite{alvesbatista2016a, alvesbatista2022a}, ELMAG~\cite{kachelriess2012a, blytt2020a}, and CRbeam~\cite{kalashev2023a} are among the most widely used, each implementing distinct treatments of pair production, inverse Compton scattering, and photon absorption on cosmological background fields. At energies beyond a few PeV, in addition to CRPropa, the EleCa code~\cite{settimo2015a} provides an alternative for simulating \gls{UHE} photon propagation.

For \glspl{UHECR}, CRPropa~\cite{armengaud2007a, kampert2013a, alvesbatista2016a, alvesbatista2022a} and SimProp~\cite{aloisio2012b, aloisio2017a} remain arguably the most popular tools. Both include the key energy-loss processes. However, only CRPropa performs fully three-dimensional simulations that incorporate both magnetic deflections and particle interactions. At lower \gls{CR} energies, the GALPROP~\cite{moskalenko2011a, porter2022a} and DRAGON~\cite{evoli2017a, evoli2018a} frameworks offer realistic descriptions of Galactic cosmic-ray transport, accounting for injection, reacceleration, and interactions with interstellar gas and radiation fields.

A particularly appealing feature of CRPropa~3~\cite{alvesbatista2016a, alvesbatista2022a} is its unified treatment of ultrarelativistic messengers (\glspl{CR},  gamma rays, and neutrinos) within a single computational framework. This consistency enables detailed multi-messenger studies, revealing correlations between different particle species, spectral connections across energy bands, and the cosmological evolution of their sources.

\smallskip
Note that while (semi-)analytical treatments provide useful insights into propagation phenomena, they often assume idealised conditions, including simplified fields, continuous energy losses, or rudimentary geometries. They therefore tend to overlook critical aspects of the problem, such as the complex interplay between different messengers and the environments they traverse. Monte Carlo simulations excel in capturing these complexities, offering a more faithful representation of the underlying physics that captures, to some extent, the stochasticity inherent to propagation phenomena. Monte Carlo techniques, by tracking individual particles through these random processes, naturally reproduce the fluctuations, correlations, and secondary cascades that define observables such as spectrum, arrival directions, and arrival times. This rigorous realism is what makes them indispensable for high-precision, multi-messenger studies, and ultimately for tests of Lorentz symmetry.

\section{Lorentz symmetry and quantum gravity theories}
\label{sec:qg}

One of the most remarkable aspects of high-energy cosmic messengers is their potential to probe the fundamental nature of spacetime and gravity. The quest for a consistent theory of \gls{QG} that unifies \gls{GR} and \gls{QFT} has been a longstanding challenge in theoretical physics. In this section, I briefly describe some of the main fundamental and phenomenological (\refsec{ssec:qg:theories}) frameworks that attempt to address this challenge, focusing on their implications for Lorentz symmetry and their potential manifestations in high-energy cosmic messengers (\refsec{ssec:qg:phenomenology}).

%%%%%%%%%%%%%%%%%%%%%%%%%%%%%%%%%%%%%%%%%%%%%%%%%%%%%%%%%%%%%%%%%%%%%%%%%%%%%%
%%%%%%%%%%%%%%%%%%%%%%%%%%%%%%%%%%%%%%%%%%%%%%%%%%%%%%%%%%%%%%%%%%%%%%%%%%%%%%
\subsection{Theoretical and phenomenological frameworks}
\label{ssec:qg:theories}

In coupling the \gls{SM} to \gls{GR}, one must keep in mind that \gls{GR} is not a renormalisable theory, in the perturbative sense. As a consequence, effective phenomenological approaches such as the \gls{SME}~\cite{colladay1998a} should not be seen as a complete description of nature, but rather as a template of possible manifestations of \gls{QG} at accessible energies, akin to a phenomenological bridge between observations and a more fundamental quantum theory of spacetime. Therefore, despite its significant epistemological value, only genuinely ontological theories of \gls{QG} can ultimately inform on the true nature of spacetime and gravity. Several such approaches indeed predict explicit or deformed violations of Lorentz symmetry.

Historically, Lorentz symmetry emerged as the natural explanation for the failure to detect a preferred frame (the ether) in Maxwell's electrodynamics and the rather revolutionary postulate of the constancy of the speed of light for all inertial observers (see, e.g., refs.~\cite{earman1982a,  will2006a, will2014a} for historical accounts). This symmetry can be seen as less about the invariance of physical laws under frame transformations, and more about how the very architecture of spacetime encodes the principles of causality and the finite speed of information transfer. In fact, it is arguably the most deeply rooted symmetry in modern physics, being directly linked to both \gls{GR} and the \gls{SM}; it is no surprise that many approaches to quantise gravity lead to its modification or complete breakdown.

%    Quantum Gravity Approaches
%    ├── Unification-based (String, AdS/CFT)
%    ├── Canonical background-free (LQG)
%    ├── Discrete-causal (CST, CDT, GFT)
%    ├── Continuum field-theoretic (AS, HL, HD gravity)
%    ├── Emergent-information (Holography, Tensor networks)
%    └── Mathematical hybrids (Twistors, NCG, etc.)

\medskip
\emph{String theory}~\cite{schwarz1982a, polchinski1996b, aharony2000a, mukhi2011a} is arguably the most popular candidate for a theory of \gls{QG}. It is based on the idea that different vibrational modes of one-dimensional fundamental entities or \emph{strings} (as opposed to point-like particles) correspond to different particles~\cite{polchinski1996a, aharony2000a, mukhi2011a}. This includes the mediator of gravitational interactions, the graviton~\cite{scherk1974a}. Consistency of the theory requires extra spacetime dimensions, adding up to a total of 10~dimensions in superstring theories and 11 in M-theory~\cite{witten1995a}. 

A major development within this framework is the discovery of a relation between \gls{AdS} and \gls{CFT}, known as the \acrshort{AdS/CFT} correspondence~\cite{maldacena1998a}, which conjectures an exact duality between a gravitational theory defined in a $(d+1)$-dimensional \gls{AdS} spacetime and a $d$-dimensional boundary described by \gls{CFT}~\cite{hubeny2015a}, suggesting that gravitational dynamics emerge from the entanglement structure of the boundary theory.

In many formulations of string theory, Lorentz symmetry can be spontaneously broken due to non-zero tensor \acrlongpl{VEV}, thereby violating Lorentz symmetry (e.g., refs.~\cite{kostelecky1989a, kostelecky1989b, kostelecky1989c, potting1998a, frey2003a, sudarsky2003a, mavromatos2011c, chang2012b}) -- this provides one route to observational constraints\footnote{There is a rather common misconception that string theory is neither testable nor falsifiable~\cite{ellis2014b, ritson2015a}. While these worries are well founded considering the framework of string theory as a whole, this ultra-positivist view tends to overlook the fact that certain string-motivated constructions combined with consistency conditions can yield empirically testable predictions~\cite{hewett1989a, vafa2005a, acharya2012a, halverson2018a}, though not fully falsifiable~\cite{dawid2013a, dawid2019a, carroll2019b}.} with the astrophysical methods discussed in this review. This can sometimes be accompanied by \gls{CPT} violation and \gls{LIV}~\cite{greenberg2002a}. Phenomenologically, this can be captured by a modified dispersion relation as in \refeq{eq:mdr_general}~\cite{mavromatos2023a}. Moreover, non-local / non-commutative effects can arise in certain backgrounds, leading to further deviations from standard Lorentz-invariant \gls{QFT}~\cite{seiberg1999a}.

\smallskip
\emph{Non-commutative geometry}~\cite{doplicher1995a, szabo2003a} can be seen either as a starting point for \gls{QG} or as a structural feature of full-fledged \gls{QG} theories. It postulates that spacetime coordinates become non-commuting operators at very small scales, typically near the Planck length, leading to a ``fuzzy'' or quantised structure of spacetime~\cite{connes1995a}. It is characterised by coordinate operators that fail to commute:
\begin{equation}
	[x^\mu, x^\nu] \,=\, \im \ellqg^2 \theta^{\mu\nu} + \im \rho^{\mu\nu}_{\alpha} x^{\alpha} \ellqg \,=\, 
		\im \dfrac{\hbar^2 c^2}{\Eqg^2} \theta^{\mu\nu} + \im \dfrac{\hbar c}{\Eqg} \rho^{\mu\nu}_{\alpha} x^{\alpha}
		\,,
	\label{eq:noncommutativeST}
\end{equation}
where $\theta^{\mu\nu}$ is a dimensionless antisymmetric tensor which encodes the smoothness of spacetime considering two directions $\mu$ and $\nu$, fixing a spacetime area element, and explicitly breaking Lorentz symmetry, while $\rho^{\mu\nu}_{\alpha}$ is a position-dependent dimensionless tensor~\cite{snyder1947a}. In this case, a preferred direction given by $\theta^{\mu\nu}$ leads to direction-dependent \glspl{MDR} or birefringence, easily mapping onto \glspl{EFT}~\cite{carroll2001a}, like the \gls{SME}~\cite{douglas2001a}. Non-commutativity appears in various \gls{QG} approaches, including string theory, where it arises naturally in the presence of background fields~\cite{seiberg1999a}, as well as in \gls{LQG}~\cite{ashtekar2004a} and group field theory~\cite{oriti2012a}.

\smallskip
\textit{\Acrfull{LQG}}~\cite{rovelli2008a, ashtekar2021a} is the umbrella term encompassing a plethora of closely-related background-independent approaches~\cite{rovelli2008a, ashtekar2021a}. Within \gls{LQG}, areas and volumes are fundamentally discrete, with a granular structure at some phenomenologically-relevant energy scale $\Eqg$, often described by polymer-like quantised states~\cite{ashtekar2003a, ashtekar2004a}, semi-classical weave states~\cite{ashtekar1992b}, or spin networks~\cite{rovelli1995b}. The scale of this discreteness, which can be viewed as a fundamental length scale, $\ell_\text{QG}$, reflects the ``resolution'' of spacetime. Loop phenomenology impacts not only high-energy particles, but also cosmology, including the treatment of the Big Bang singularity~\cite{bojowald2001a, ashtekar2006a}, as well as energy-dependent birefringence~\cite{gambini1999a, alfaro2002a}, among others~\cite{addazi2022a}. 

\Gls{LQG} provides a background-independent quantisation of \gls{GR}, avoiding perturbative non-renormalisability and all the troubles that come with it. Works from the past decade~\cite{bojowald2013a} show that quantum deformations of spacetime symmetries naturally emerge from \gls{LQG} corrections, producing a deformed Poincaré algebra characteristic of \gls{DSR}. This framework generates modified dispersion relations from first principles while maintaining background independence.

\smallskip
\emph{Group field theory}~\cite{freidel2005a} is a closely related framework, often seen as a sort of second quantisation of \gls{LQG}, in particular its covariant spin foam formulation~\cite{reisenberger1997a}. It defines a \gls{QFT} on a group manifold rather than on spacetime, whose quanta are the nodes of spin networks~\cite{rovelli1995b}. Spacetime then emerges as a collective or condensate phase thereof. At a fundamental level, spacetime Lorentz invariance is not manifest, due to the absence of an underlying geometric structure; but at higher levels it reappears, being recovered in some appropriate continuum~/ semiclassical limit, but not below, owing to the discreteness of the emergent spacetime. Some formulations display deformed Poincaré or \gls{DSR}-like symmetries, suggesting that spacetime symmetry itself may arise from the quantum dynamics of geometry~\cite{girelli2006a, amelinocamelia2011a}.
% Spacetime Lorentz invariance is not manifest at the fundamental (pre-geometric) level

\smallskip
\emph{Causal set theory}~\cite{surya2019a} shares with \gls{LQG} the notion of a fundamentally discrete spacetime, composed of a set of points with only order relations (causality) defining the structure of spacetime~\cite{bombelli1987a}. The ordering of the causal set relates to the ordering of events in spacetime, which could give rise to stochastic effects, thereby affecting equations~\refeq{eq:mdr_general} and \refeq{eq:velocity_dEdp}.
A related but technically distinct approach is \emph{causal dynamical triangulations}~\cite{ambjorn2012a, loll2020a}, which constructs a discrete spacetime geometrically, preserving causal ordering. Within both of these frameworks, Lorentz symmetry arises as a large-scale statistical feature of an underlying discrete causal structure which can be locally Lorentz-violating.

\smallskip
The \emph{generalised uncertainty principle}~\cite{tawfik2014a, bosso2023a} extends the standard Heisenberg relation by incorporating quantum-gravitational corrections that imply the existence of a minimal measurable length~\cite{maggiore1993a, maggiore1994a, kempf1995a, garay1995a, ali2009a}. This deformation alters the phase-space structure, leading to \glspl{MDR} and an energy-dependent notion of momentum, naturally connecting with deformed kinematical frameworks such as \gls{DSR}. 

\smallskip
\emph{Asymptotic safety}~\cite{eichhorn2018a, eichhorn2024a} is an approach to quantum gravity that posits the existence of a non-trivial ultraviolet fixed point in the renormalisation group flow~\cite{platania2020a} of gravitational couplings, which would imply gravity can be consistently quantised at high energies without any new degree of freedom~\cite{weinberg1979c, reuter1998a, niedermaier2007a, eichhorn2020a}. In this framework, Lorentz symmetry is typically preserved, but some studies have tapped into one of the aspects of asymptotic safety -- the renormalisation group flow -- to explore the possibility of Lorentz-violating operators arising at higher energies~\cite{reuter2004a, eichhorn2020b}.

\bigskip
\Gls{GR} can be understood within the framework of an \acrlong{EFT} valid at energies much lower than the Planck scale~\cite{donoghue1994a, donoghue1994b}. This pragmatic approach regards the Einstein-Hilbert action as the leading term in a low-energy expansion of a more fundamental quantum theory of gravity, even if its microscopic completion is not known. Quantum corrections to classical \gls{GR} can then be computed systematically by including all higher-dimension operators compatible with diffeomorphism invariance, suppressed by powers of the Planck energy scale ($\Epl$). In this case, general relativity emerges as the infrared limit of a more general quantum field theory of gravity, with new operators or degrees of freedom becoming relevant at higher energies. As a consequence, this approach can potentially connect gravitational \gls{EFT} with renormalisable scenarios such as asymptotic safety or string theory~\cite{donoghue2024a}. In this case, Lorentz symmetry is preserved at all scales, by construction. Nevertheless, the theory can be extended to include Lorentz-violating operators, thereby connecting it with the \gls{SME} framework~\cite{colladay1998a}.

\smallskip
The \emph{\acrfull{SME}} is an \gls{EFT} that extends the \gls{SM} to accommodate a description for gravity~\cite{colladay1998a, kostelecky2004a}. It is generally described by higher-dimension operators that are suppressed by some high-energy scale ($\Eqg$), usually taken to be the Planck scale. In doing so, some tensor fields acquire non-zero vacuum expectation values, leading to changes in Lorentz symmetry, in particular its breaking, as in the case of \gls{LIV}. Therefore, within this framework, deviations from Lorentz invariance follow naturally from the structure of a \gls{QG} theory, rather than being imposed ad hoc. While this is a phenomenological consequence of \emph{some} \gls{QG} theories, Lorentz violation does not necessarily imply that gravity can be quantised. 

The \gls{SME} incorporates all possible Lorentz-violating terms that can be constructed from the fields present in the \gls{SM} and gravitational sectors, while preserving gauge invariance and certain fundamental symmetries. It is, therefore, a tool to systematically study potential violations of Lorentz invariance in a model-independent way, regardless of the underlying \gls{QG} theory.

The widely-used \gls{mSME} is the minimal version of the \gls{SME} that contains all Lorentz-violating operators of mass dimension $d=3$ or $d=4$ built from \acrshort{SM} fields, whilst maintaining the usual gauge symmetries, $SU(3) \times SU(2) \times U(1)$. Operators of dimension $d=4$ are \acrshort{CPT}-even, while those with $d=3$ are \acrshort{CPT}-odd. Therefore, Lorentz violation associated with the latter is a natural consequence of \gls{CPT} violation; but the reverse is not necessarily true~\cite{greenberg2002a, chaichian2011a}. 

Within the \gls{mSME}, Lorentz symmetry can be broken spontaneously, through non-zero vacuum expectation values of tensor fields that permeate spacetime. These background tensors couple to the standard fields, leading to modifications in their dynamics and interactions. However, Lorentz symmetry is not broken at the level of observers, who still see the same physics regardless of their inertial frame of reference. Instead, it is the particles themselves that experience Lorentz violation due to their interactions with these background fields.

The non-minimal \gls{SME} generalises the framework to include operators of arbitrary dimension, i.e., $d>4$, which are not necessarily renormalisable, but which are expected to be suppressed by the \acrshort{QG} energy scale, $\Eqg$. These higher-dimension operators can lead to a variety of phenomenological effects, including modified dispersion relations and anomalous interactions, which change the propagation of particles over long distances.

\bigskip
In \gls{LIV} scenarios, Lorentz symmetry is \emph{explicitly broken}, which directly modifies the usual energy-momentum dispersion relation. This reflects the existence of a preferred frame, commonly associated with the cosmic microwave background or some abstract notion of vacuum rest frame. The conventional energy-momentum conservation laws remain intact, which allows for novel kinematic effects such as shifted reaction thresholds and anisotropies in propagation~\cite{coleman1999a}. For further details see, for example, refs.~\cite{mattingly2005a, liberati2009a, tasson2014a, addazi2022a}.

In contrast, \gls{DSR} aims to preserve the relativity principle while \emph{deforming} the symmetry structure. Here, the underlying Poincaré algebra is modified in such a way that another invariant scale appears in addition to the speed of light ($c$), being associated with the \gls{QG} energy scale ($\Eqg$) or, equivalently, a minimal length ($\ellqg$). The deformation affects both the dispersion relation and the law of composition of momenta, which become correlated and non-linear~\cite{amelinocamelia2001a, amelinocamelia2002a, kowalskiglikman2002a, magueijo2002a, magueijo2003a}. This non-linearity gives rise to the notion of \emph{relative locality}, wherein the localisation of events depends on the observer's state of motion~\cite{amelinocamelia2011c, amelinocamelia2011d}. Unlike \gls{LIV}, no preferred frame exists in \gls{DSR} as invariance is preserved under a deformed set of transformations. Reviews can be found in refs.~\cite{kowalskiglikman2005a, amelinocamelia2010a, amelinocamelia2013a, addazi2022a, arzano2023a}.

\bigskip
When searching for quantum-gravitational effects using astrophysical observations of high-energy cosmic messengers, one typically looks for tiny deviations from standard physics that accumulate over large distances or timescales, ultimately impacting some observable measured at Earth. The main observables in this case are those influenced by changes in particle propagation, such as modified interaction thresholds, energy-dependent time delays, and oscillations. Other observables include changes in particle decays, oscillations, and polarisation, among others~\cite{addazi2022a, amelinocamelia2013a, alvesbatista2025a}.

%%%%%%%%%%%%%%%%%%%%%%%%%%%%%%%%%%%%%%%%%%%%%%%%%%%%%%%%%%%%%%%%%%%%%%%%%%%%%%%
%%%%%%%%%%%%%%%%%%%%%%%%%%%%%%%%%%%%%%%%%%%%%%%%%%%%%%%%%%%%%%%%%%%%%%%%%%%%%%%
\subsection{Phenomenological consequences}
\label{ssec:qg:phenomenology}

%%%%%%%%%%%%%%%%%%%%%%%%%%%%%%%%%%%%%%%%%%%%%%%%%%%%%%%%%%%%%%%%%%%%%%%%%%%%%%%
\subsubsection{Modified dispersion relations (MDRs)}
\label{sssec:qg:mdr}

\acrshort{QG}-induced modifications of particle dispersion relations affect the kinematics of interactions, as described in \refsec{ssec:qg:theories}. The phenomenology depends on whether \glspl{MDR} are universal (same coefficients for all particles) or particle-dependent, and whether they are combined with modified conservation laws. Non-universality introduces complexity, as different correction coefficients in the dispersion relations of interacting particles lead to a wide variety of possible predictions (e.g., ~\cite{jacobson2003b, lehnert2003a, mattingly2003a, heyman2004a, baccetti2012b}). 

From a phenomenological perspective, one of the most significant consequences of several \gls{QG} theories is the violation (\acrshort{LIV}) or deformation (\gls{DSR}) of Lorentz symmetry, which directly changes the energy-momentum dispersion relation~\cite{addazi2022a, amelinocamelia2002e}. A reasonable starting point to describe \gls{QG}-induced \glspl{MDR} is to add a term that encapsulates the deviations from Lorentz symmetry, assuming analyticity as energy and momentum approach the special-relativistic limit. This \gls{MDR}, for a particle $a$, can be written as:
\begin{equation}
	E^{2} = m_{a}^{2} c^4 + p^2 c^2 + f_{a}(E, \vec{p}) \,,
	\label{eq:mdr_general}
\end{equation}
where the function $f_{a}$ can be just about anything, depending on the specificities of the \acrshort{QG} model. Naturally, there might be formulations which do not fit this parameterisation, although a series-like ansatz combining powers of $E$ and $p$ does tend to be quite general. 

Phenomenologically, \glspl{MDR} like \refeq{eq:mdr_general} depend on whether the modifications are universal, and whether the usual energy-momentum conservation laws remain unaltered or are themselves deformed in accordance with a modified relativity principle. These two principles help separate two interesting frameworks, \gls{LIV} and \gls{DSR}, although there are others.

\bigskip
Assuming small deviations from \gls{SR}, the function $f_a$ can be expanded in a power series. For rotational invariance in the preferred frame and in the ultrarelativistic limit ($E \approx pc$), this yields:
\begin{equation}
	f_a \left( E, \vec{p} \right) \,\approx\,  f_a \left( p \right) \,=\,
		\left( pc \right)^2  \sum_{n=0}^{\infty}
		\, \chi^{(a)}_{n} \, 
		\left( \dfrac{p c}{\Eqg} \right)^{n}  \,.
	\label{eq:mdr_series_iso}
\end{equation}
Although this may sound like a strong assumption, Lorentz symmetry is preserved to very high accuracy, so deviations are expected to be small~\cite{kostelecky2011a}. More general formulations include anisotropic corrections with preferred spatial directions and mixed energy-momentum powers ($E^{j}(pc)^{n-j}$) for boost-violating frameworks, though the ultrarelativistic approximation captures the leading-order behaviour for most astrophysical applications.

A common simplification is to consider only the leading-order correction, truncating at finite order ($n$):
\begin{equation}
	f_a \left( p \right) \,\approx\,
	\chi^{(a)}_{n} \, \left( pc \right)^2  \, \left( \dfrac{p c}{\Eqg} \right)^{n}  \,.
	\label{eq:mdr_simple}
\end{equation} 
Phenomenological \glspl{MDR} inspired by \gls{EFT}, such as the \gls{SME}~\cite{colladay1998a}, typically consider only $n=1,2$, as higher-order operators are increasingly suppressed by $\Eqg$.

\bigskip
Different \gls{QG} approaches yield specific forms of \glspl{MDR}. Non-commutative spacetimes introduce corrections with inverse powers and logarithmic terms in the four-momentum~\cite{douglas2001a}. Ho\v{r}ava-Lifshitz gravity~\cite{horava2009a} leads to even powers in momentum due to anisotropic scaling between space and time. Rainbow gravity~\cite{magueijo2004a} produces energy-dependent metrics that modify the dispersion relation through the Casimir invariant. In \gls{DSR} scenarios, the \gls{MDR} preserves a modified relativity principle and is typically universal ($f_a = f$ for all particles), often taking forms like~\cite{magueijo2003a}:
\begin{equation}
	E^2 f_1^2(E) - p^2 c^2 f_2^2(E) \,=\, m^2 c^4 \,,
	\label{eq:fullMDR_magueijo}
\end{equation}
with model-dependent functions $f_1(E)$ and $f_2(E)$.

\bigskip
A common phenomenological parameterisation in \gls{DSR} is the first-order approximation~\cite{amelinocamelia2004a, kowalskiglikman2005a}:
\begin{equation}
	f(E, \vec{p}) \,=\, \chi_{1}  \, \dfrac{p c}{\Eqg} \, p^2 c^2  \,,
	\label{eq:mdr_dsr1}
\end{equation}
which arises naturally in $\kappa$-Minkowski spacetime~\cite{lukierski1991a, majid1994a, lukierski2017a} and geometric approaches involving curved momentum spaces~\cite{girelli2007a, amelinocamelia2011c, barcaroli2015a}. Stochastic modifications inspired by spacetime foam~\cite{wheeler1955a, hawking1978a, carlip2023a} take similar forms but treat the coefficient as a stochastic variable~\cite{ng1994a, schreck2013a, hossenfelder2013f}. It should be emphasised that in \gls{DSR}, the deformation is accompanied by non-trivial composition laws for energy and momentum, as discussed in \refsec{sssec:qg:compositionLaws}, so phenomenological effects cannot be inferred from the \gls{MDR} alone.

\bigskip
It is not my goal to provide an exhaustive list of \glspl{MDR} arising from various \gls{QG} approaches found in the literature. Instead, I focused on connecting the underlying theoretical frameworks with their phenomenological consequences, namely the modifications of the dispersion relation. 

Given the importance of interaction thresholds in interpreting multi-messenger observations, it is crucial to understand how they are affected by \glspl{MDR}. Some threshold theorems~\cite{mattingly2003a} ensure that under \gls{LIV}, minimum and maximum thresholds occur for head-on and rear-end collisions if: (i) energy depends only on momentum magnitude (rotational invariance); (ii) energy increases monotonically with momentum; (iii) energy and momentum are additive and conserved. In the general case, forfeiting these assumptions, the situation can be much more complex~\cite{baccetti2012b}. For \gls{DSR}, the picture is completely different, as both dispersion relations and conservation laws are modified, leading to non-linear effects that can significantly alter interaction kinematics~\cite{heyman2004a}.

%%%%%%%%%%%%%%%%%%%%%%%%%%%%%%%%%%%%%%%%%%%%%%%%%%%%%%%%%%%%%%%%%%%%%%%%%%%%%%%
\subsubsection{Altered composition laws}
\label{sssec:qg:compositionLaws}

Some \gls{QG} approaches, particularly those based on \gls{DSR}, predict modifications not only to the dispersion relations of particles but also to the laws governing the composition of momenta. These altered composition laws reflect the non-trivial geometry of momentum space in these theories, leading to non-linear and energy-dependent addition rules for momenta. 

In general, the composition of two momenta $p_1^\mu$ and $p_2^\mu$ is denoted as $p_1^\mu \oplus p_2^\mu$, where `$\oplus$' represents the deformed addition operation. Unlike standard momentum addition, which is linear and commutative, these deformed laws can be non-linear, non-commutative, and even non-associative, depending on the specific \gls{DSR} model, leading to relations such as:
\begin{equation}
	p_1^\mu \oplus p_2^\mu \,\neq\, p_2^\mu \oplus p_1^\mu \,.
\end{equation}
As a consequence, \emph{relative locality}~\cite{amelinocamelia2011c, amelinocamelia2011d} emerges, where the localisation of events in spacetime depends on the observer's frame of reference. This leads to novel phenomenological effects, such as energy-dependent time delays and modified interaction thresholds, which can be probed with high-energy astrophysical observations.

Several explicit formulations of deformed composition laws exist in the literature, each corresponding to different choices of basis in the underlying algebraic structure. They can usually be cast in the general form:
\begin{align}
	E_{\oplus} &= E_1 \oplus E_2 = w_{E_1}(E_1, E_2, \vec{p}_1, \vec{p}_2) \, E_1 + w_{E_2}(E_1, E_2, \vec{p}_1, \vec{p}_2) \, E_2  \,, \\
	\vec{p}_{\oplus} &= \vec{p}_1 \oplus \vec{p}_2 = w_{p_1}(E_1, E_2, \vec{p}_1, \vec{p}_2)\, \vec{p}_1 + w_{p_2}(E_1, E_2, \vec{p}_1, \vec{p}_2) \, \vec{p}_2 \,,
\end{align}
where the functions $w_{E_i}$ and $w_{p_i}$ encapsulate the deformation effects, which typically depend on the energies and momenta of the individual particles being combined.

The most common bases used in studies include: bicrossproduct~\cite{majid1994a, borowiec2010a}, Magueijo-Smolin~\cite{magueijo2002a, magueijo2003a}, \gls{DCL1}~\cite{carmona2020b}, DSR1~\cite{amelinocamelia2001a, amelinocamelia2002b}, among others~\cite{kosinski1995a}. Note that these different bases are connected to each other by coordinate transformations that redefine energy and momentum variables~\cite{kowalskiglikman2002a}. In reality, physical predictions should be invariant under such changes of basis, though calculations may be simpler in one basis versus another.

%%%%%%%%%%%%%%%%%%%%%%%%%%%%%%%%%%%%%%%%%%%%%%%%%%%%%%%%%%%%%%%%%%%%%%%%%%%%%%%
\subsubsection{Interaction thresholds}
\label{sssec:qg:modifiedThresholds}

In the presence of \glspl{MDR}, the thresholds for particle interactions can be significantly altered. The modified dispersion relations can lead to changes in the kinematic constraints that govern the allowed energy and momentum configurations for interactions. This can result in new thresholds for processes that were previously forbidden or in the modification of existing thresholds.

Consider the archetypical case of the \gls{MDR} altered through the term given by \refeq{eq:mdr_simple}. It is possible to derive modified threshold conditions for two-particle interactions. Some of the most relevant processes for high-energy astrophysics were already presented in \refsec{ssec:propagation:interactions}, and are discussed below in the context of modified interaction thresholds due to \glspl{MDR}.

\begin{figure}[htb!]
	\centering
	\includegraphics[width=0.495\columnwidth]{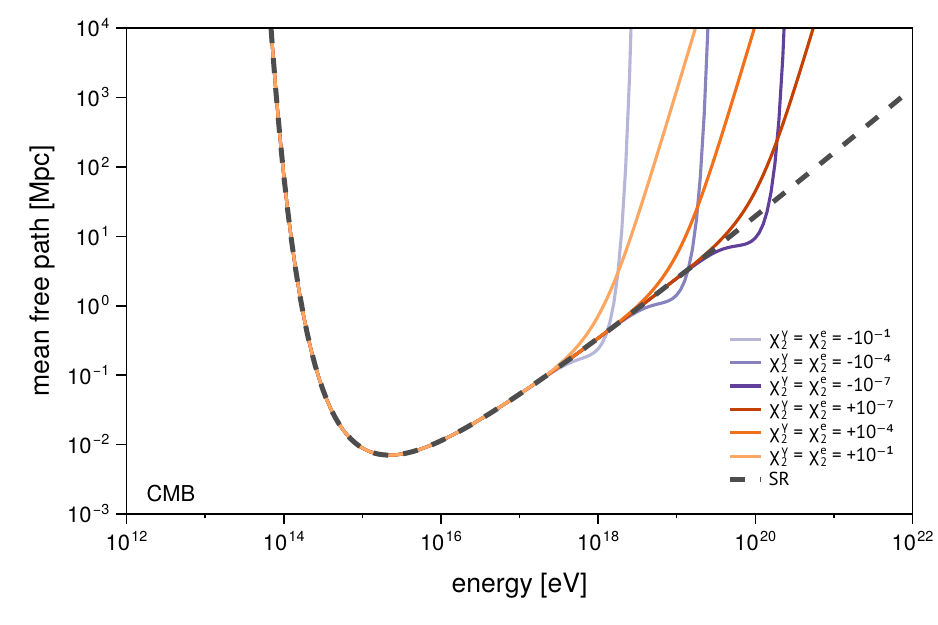}
	\includegraphics[width=0.495\columnwidth]{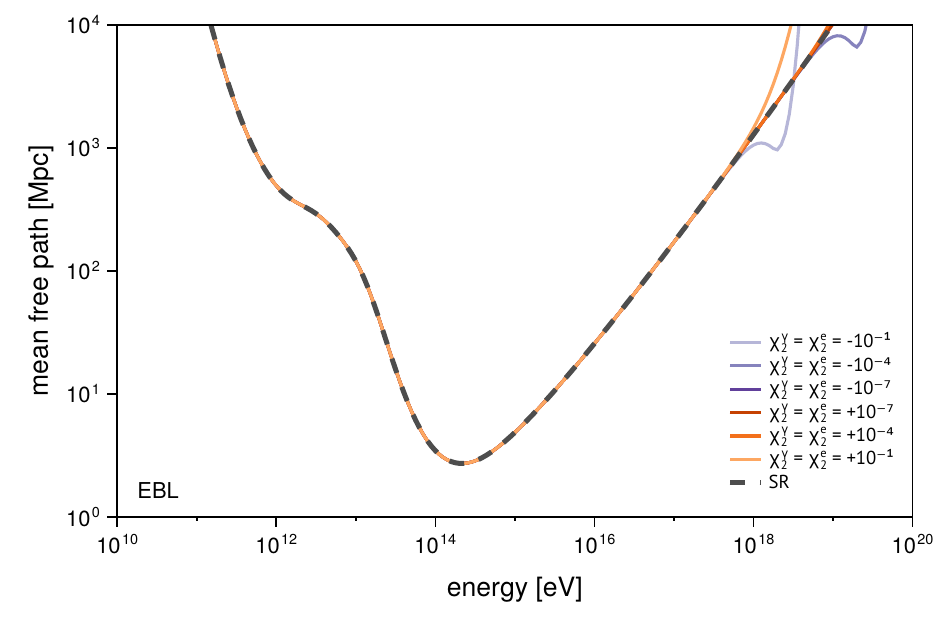}
	\caption{Mean free path for Breit-Wheeler pair production including second-order \gls{LIV} effects and the \gls{MDR} given by \refeq{eq:mdr_simple}. The left panel shows the results for interactions with \gls{CMB} photons, whereas the right panel corresponds to interactions with the \gls{EBL} (model from \citeref{saldanalopez2021a}). Shades of orange represent the superluminal case, whereas shades of purple correspond to the subluminal case. The \gls{SR} curve is shown as a dashed line. Figure adapted from \citeref{saveliev2024a}.}
	\label{fig:pp_liv}
\end{figure}

\myParagraph{Breit-Wheeler pair production} Pair production by photons ($\gamma + \gamma_\text{bg} \to e^+ + e^-$) is one of the most important interactions affecting the propagation of high-energy gamma rays through cosmological distances. The threshold for this process is particularly sensitive to \gls{QG}-induced \glspl{MDR}~\cite{saveliev2024a}:
\begin{equation}
	s_\text{thr}^\text{PP} = p_{\gamma}^{2} c^2 \, \left[ 4 \left(\dfrac{m_{e}c}{p_{\gamma}}\right)^{2} + \dfrac{\chi_{n}^{e}}{2^{n}} \left(\dfrac{p_{\gamma} c}{\Eqg}\right)^{n} \right]  \,,
	\label{eq:sThr_qg_pp}
\end{equation}
where $p_{\gamma}$ is the momentum of the incoming high-energy photon, or conversely, for the background photon minimum energy:
\begin{equation}
	\varepsilon_\text{thr}^\text{PP} = p_{\gamma} c \left[ \dfrac{m_{e}^{2} c^{2}}{p_{\gamma}^{2}} + \dfrac{1}{4} \, \left( \dfrac{\chi_{n}^{e}}{2^{n}} - \chi_{n}^{\gamma} \right) \, \left( \dfrac{p_{\gamma} c}{\Eqg} \right)^n \right] \,.
	\label{eq:eThr_qg_pp}
\end{equation}
It is evident that positive (negative) values of the \gls{LIV} parameter for photons ($\chi_{n}^{\gamma}$) increase (decrease) the threshold energy for pair production, potentially allowing high-energy photons to propagate further than expected in standard physics. The mean free path for Breit-Wheeler pair production considering \gls{LIV} effects is shown in \reffig{fig:pp_liv}.

\begin{figure}[htb!]
	\centering
	\includegraphics[width=0.495\columnwidth]{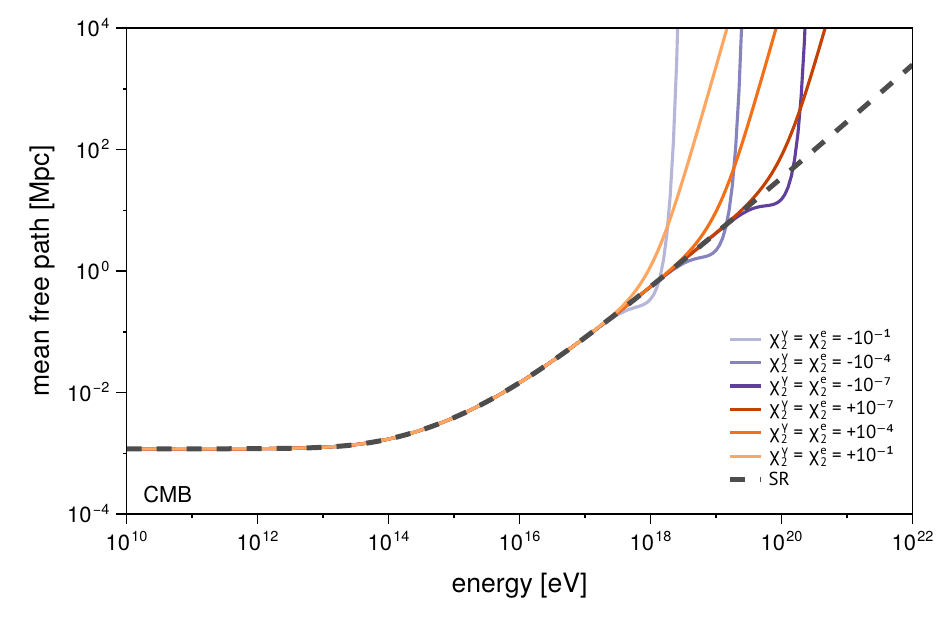}
	\includegraphics[width=0.495\columnwidth]{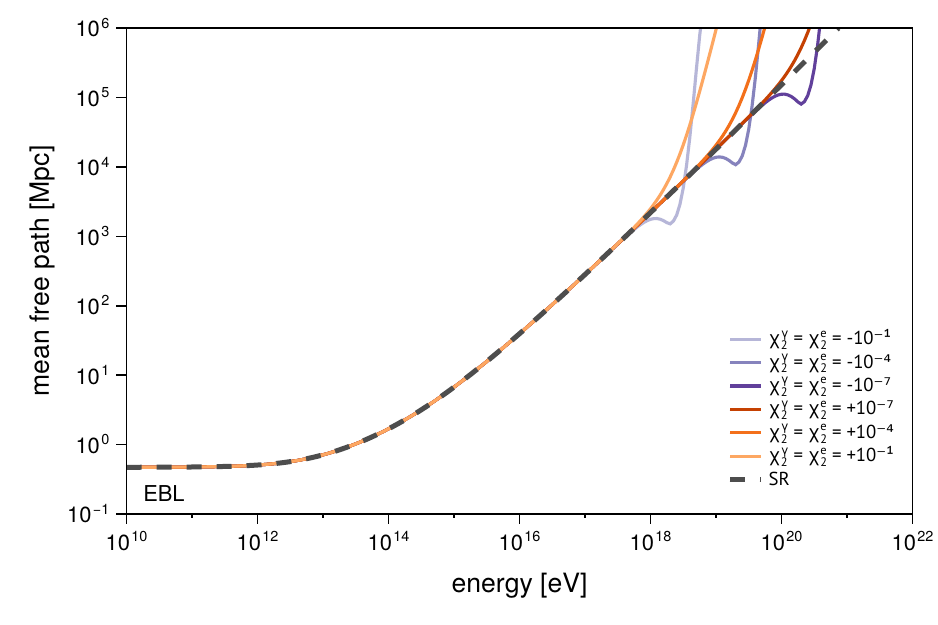}
	\caption{Mean free path for inverse Compton scattering including second-order \gls{LIV} effects and the \gls{MDR} given by \refeq{eq:mdr_simple}. The left panel shows the results for interactions with \gls{CMB} photons, whereas the right panel corresponds to interactions with the \gls{EBL} (model from \citeref{saldanalopez2021a}). Shades of orange represent the superluminal case, whereas shades of purple correspond to the subluminal case. The \gls{SR} curve is shown as a dashed line. Figure adapted from \citeref{saveliev2024a}.}
	\label{fig:ic_liv}
\end{figure}

\myParagraph{Inverse Compton scattering} High-energy electrons can scatter off low-energy background photons, transferring energy to the photons in the process ($e^\pm + \gamma_\text{bg} \to e^\pm + \gamma$). The threshold for this process is also modified by \glspl{MDR}~\cite{saveliev2024a}:
\begin{equation}
	s_\text{thr}^\text{ICS} = p_{e}^{2} c^2 \, \left[ \left(\dfrac{m_{e}c}{p_{e}}\right)^{2} + \chi_{n}^{e} \left(\dfrac{p_{e} c}{\Eqg}\right)^{n} \right]  \,.
	\label{eq:sThr_qg_ics}
\end{equation}
In this process, photons of energy $\varepsilon$ can interact with the electrons, so $\varepsilon_\text{thr}^\text{ICS} = 0$. The mean free path for inverse Compton scattering is shown in \reffig{fig:ic_liv}.

\begin{figure}[htb!]
	\centering
	\includegraphics[width=0.495\columnwidth]{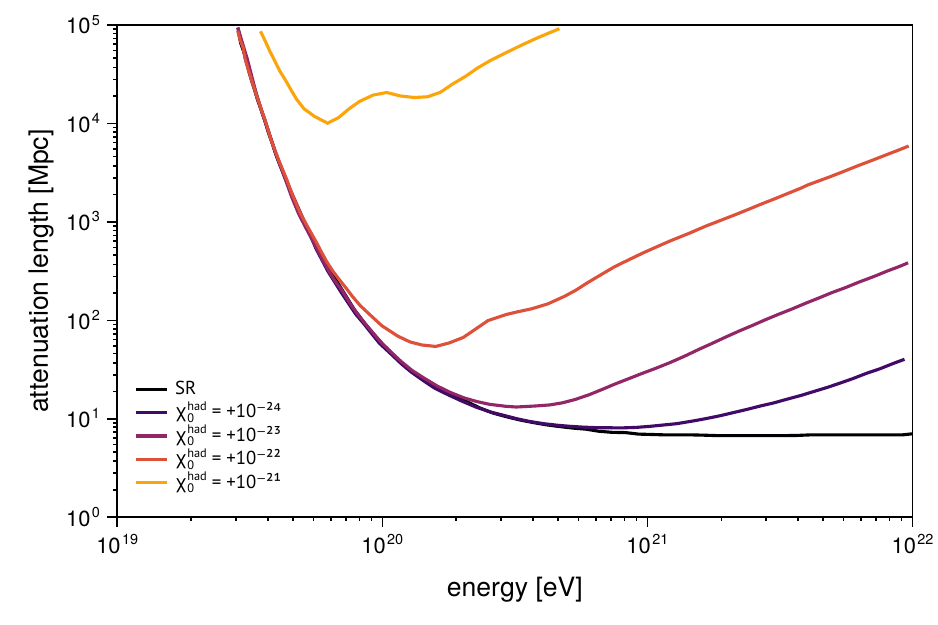}
	\caption{Attenuation length for photoproduction of pions considering \gls{LIV} effects of order 0, according to \refeq{eq:mdr_series_iso}. Here $\chi_0^\text{had} = \frac{1}{2}\chi_0^{\pi} = \chi_0^\text{p}$. Figure adapted from \citeref{auger2022a}.}
	\label{fig:ppp_liv}
\end{figure}

\myParagraph{Photoproduction of pions} High-energy protons or neutrons can interact with background photons to produce mesons, as discussed in \refsec{sssec:propagation:interactions:crs}. The two most relevant processes are the photoproduction of neutral and charged pions ($p + \gamma_\text{bg} \to p + \pi^0$ or $p + \gamma_\text{bg} \to n + \pi^+$). The threshold for this process is also affected by \glspl{MDR}, leading to a transcendental equation for the threshold energy. For some partial analytical solutions, see, for instance, \citerefs{anchordoqui2018c, li2021b, burde2021a, burde2021b, he2024b}.
The attenuation length\footnote{The attenuation length is defined as $\left(\frac{1}{E} \, \frac{\dd E}{\dd x}\right)^{-1}$. It is not necessarily the same as the mean free path, given by \refeq{eq:mfp}.} for photoproduction of pions considering \gls{LIV} effects is shown in \reffig{fig:ppp_liv}.

\begin{figure}[htb]
	\centering
	\includegraphics[width=0.495\columnwidth]{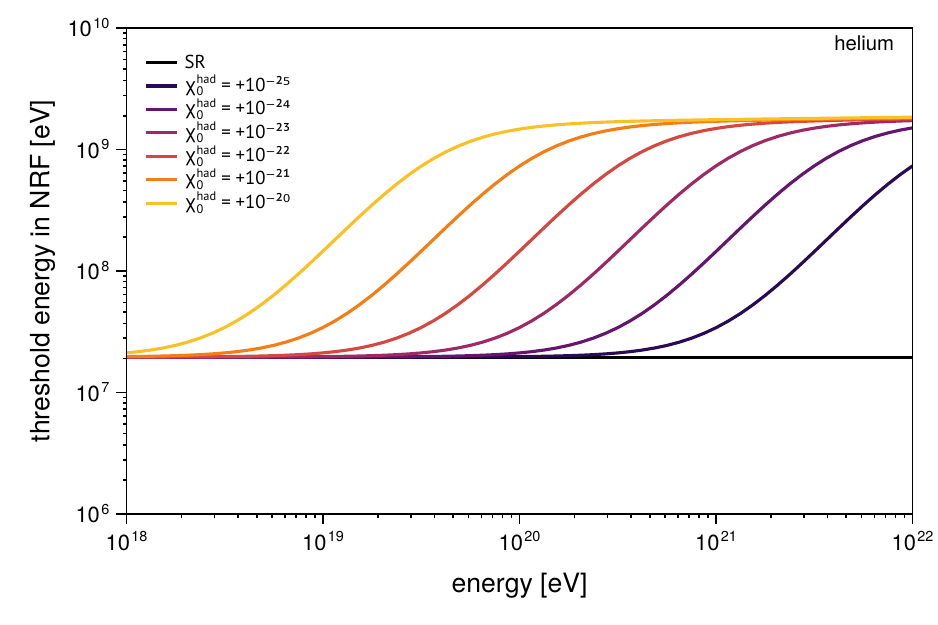}
	\includegraphics[width=0.495\columnwidth]{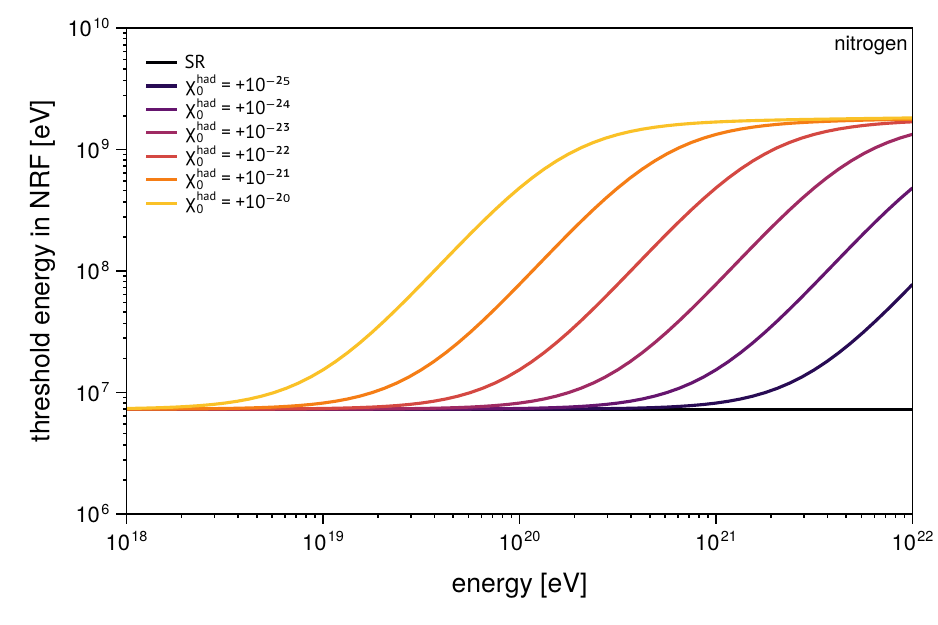}
	\caption{Threshold energy of the target photon ($\varepsilon^\prime$), in the nucleus rest frame, for photodisintegration. Different lines correspond to different \gls{LIV} coefficients, according to \refeq{eq:mdr_series_iso} truncated at order $n=0$. The left panel corresponds to the case of a helium nucleus, and the right is for a nitrogen nucleus. Here $\delta_\text{had, n} = \chi_n^{\text{had}} / \Eqg^n$.}
	\label{fig:pd_liv}
\end{figure}

\myParagraph{Photodisintegration} 
The case of nuclear photodisintegration is more complex due to the composite nature of nuclei. It is not even clear if Lorentz-violating effects should be applied to the nucleus as a whole or to its individual nucleons. The complexities of Lorentz-symmetry breaking in composite systems are discussed in more detail in \refsec{sec:discussion:thresholds}.
Detailed calculations of photodisintegration thresholds under \gls{LIV} were presented in \citerefs{galaverni2008a, saveliev2011a, guedeslang2022a}, for the \gls{MDR} given by \refeq{eq:mdr_simple}. The energy threshold of the background photon in the nucleus rest frame ($\varepsilon^\prime$) is shown in \reffig{fig:pd_liv} for various \gls{LIV} coefficients, for two representative nuclei, helium and nitrogen, following the parametrisation from \citerefs{guedeslang2018a, guedeslang2022a}. 

% In \gls{LIV} scenarios, both approaches have been considered in the literature~\cite{stecker2009a, sadeh2014a}. When applying \glspl{MDR} to individual nucleons, the threshold for photodisintegration can be expressed as:
% The threshold for this process depends on the internal structure of the nucleus and the specific \gls{MDR} applied to its constituent nucleons. Detailed analyses can be found in \citerefs{galaverni2008a, stecker2009a, sadeh2014a}.

%%%%%%%%%%%%%%%%%%%%%%%%%%%%%%%%%%%%%%%%%%%%%%%%%%%%%%%%%%%%%%%%%%%%%%%%%%%%%%%
\subsubsection{New processes}
\label{sssec:qg:newProcesses}

A direct consequence of the \acrlongpl{MDR} described in \refsec{sssec:qg:mdr} is the possibility of new particle processes that are otherwise forbidden in the \gls{SM} considering \gls{SR}. In the case of \gls{LIV}, the explicit breaking of Lorentz symmetry allows for processes that violate standard kinematic constraints, leading to novel decay channels and interactions.
In \gls{DSR}, while Lorentz symmetry is preserved in a deformed sense, single-particle decays like photon decay or vacuum Cherenkov are generically forbidden; threshold anomalies of standard reactions are at most mildly modified.

Below I illustrate several of these processes, following results obtained from \glspl{EFT}, considering $\Eqg = \Epl$. The \gls{MDR} assumed here is the widely-used form given by \refeq{eq:mdr_simple}.

\myParagraph{Photon decay} In \gls{SR}, energy-momentum conservation prevents a photon from decaying. However, modifications of the dispersion relation can allow this process to occur above a certain energy threshold. Within extensions of \gls{QED}, this process can be represented as 
\begin{equation}
	\gamma \to f^+ + f^- \,,
\end{equation}
where $f$ is a charged fermion, typically an electron or positron. Threshold conditions are discussed in \citeref{coleman1997a, jacobson2003b}, while decay rates and spectra can be found in \citerefs{jacobson2003b, rubtsov2012a}.

\myParagraph{Vacuum Cherenkov radiation} Depending on the values of the coefficients in \glspl{MDR}, charged fermions can spontaneously emit photons in vacuum~\cite{coleman1997a, jacobson2002a, lehnert2004b, lehnert2004a},
\begin{equation}
	f^\pm \to f^\pm + \gamma \, .
\end{equation}
Emission rates and bounds for modified Maxwell and fermion sectors with \emph{non-identical} photon and fermion coefficients have been derived in~\citet{kaufhold2006a, kaufhold2007a, klinkhamer2008a, rubtsov2012a}. The emission spectrum for a modified Maxwell theory ($n=2$ in \refeq{eq:mdr_simple}) was obtained in \citerefs{diaz2016a, saveliev2025a}.

\myParagraph{Photon splitting} In \gls{SR}, photon splitting processes such as 
\begin{equation}
	\gamma \to \gamma + \gamma  \quad\quad \text{or} \quad\quad 
	\gamma \to \gamma + \gamma + \gamma \quad\quad \text{or} \quad\quad
	\gamma \to \gamma + \gamma + \gamma + \ldots
\end{equation}
are forbidden in vacuum for on-shell photons, since they violate energy-momentum conservation. For Lorentz-violating \glspl{MDR} like \refeq{eq:mdr_simple}, the splitting into three photons becomes a viable process, since it can proceed through already-existing multi-photon vertices from \gls{QED}~\cite{kostelecky2003a, jacobson2003b}. Two-photon splitting is also allowed if additional gauge-invariant cubic operators are present in the photon sector; see the discussion in \citerefs{jacobson2003b}.

\myParagraph{Neutrino Cherenkov emission} In the Lorentz-invariant \gls{SM}, neutrinos cannot spontaneously emit photons in vacuum due to their neutral charge and the absence of direct couplings to photons. However, in \gls{LIV} scenarios with modified neutrino dispersion relations, the process 
\begin{equation}
	\nu \to \nu + \gamma 
\end{equation}
is kinematically allowed for sufficiently energetic neutrinos. Explicit kinematics and rates are given in~\citerefs{anselmi2011a, schreck2017a}; threshold analyses can be found in~\citeref{jacobson2003b}.

\myParagraph{Neutrino splitting} Another possible process for superluminal neutrinos is the emission of neutrino--anti-neutrino pairs:
\begin{equation}
	\nu_i \to \nu_i + \nu_j + \bar{\nu}_j \,,
\end{equation}
where $i$ and $j$ denote different neutrino flavours or mass eigenstates. The possibility of particle splitting from modified dispersion relations was first noted in general terms by \citet{jacobson2003b}. Dedicated calculations for neutrinos have been performed in \citerefs{carmona2011a, somogyi2019a, carmona2023b}.

\myParagraph{Neutrino charged-lepton emission} A further possibility is the emission of charged lepton pairs by superluminal neutrinos:
\begin{equation}
	\nu_\ell \to \nu_\ell + \ell^+ + \ell^- \,,
\end{equation}
where $\ell$ represents a charged lepton. This is primarily a neutral-current process mediated by the $Z$ boson~\cite{cohen2011a}, leading to significant energy losses for high-energy neutrinos. Variants of this model have been explored in \citeref{bezrukov2012a}. Alternative hypotheses, such as tachyonic dispersion relations, have also been considered~\cite{jentschura2020a}.

\myParagraph{Graviton emission} A process theoretically possible in some \gls{QG} scenarios is the spontaneous emission of gravitons by particles:
\begin{equation}
	X \to X + g \,,
\end{equation}
where $g$ denotes a graviton~\cite{kostelecky2015b}. This is the gravitational analogue of vacuum Cherenkov radiation: if the maximal attainable velocity of a particle exceeds that of gravity, it can lose energy by emitting a graviton, as first shown by \citet{moore2001a}.
A general description within the gravity sector of the \gls{SME}, including constraints from \glspl{CR} and neutrinos, is given in \citeref{kostelecky2015b}. More recently, a unified framework incorporating modified dispersion relations for both electromagnetic and gravitational channels has been presented by~\citet{artola2024a}.

%%%%%%%%%%%%%%%%%%%%%%%%%%%%%%%%%%%%%%%%%%%%%%%%%%%%%%%%%%%%%%%%%%%%%%%%%%%%%%%
\subsubsection{Chromatic time differences}
\label{sssec:qg:tof}

As a consequence of the \gls{MDR} given by \refeq{eq:mdr_general}, the group velocity of a particle $a$ becomes energy-dependent, and can be expressed as:
\begin{equation}
	v_{a} = \partDeriv{E}{p} = c \, \left( 2pc + \dfrac{1}{c} \partDeriv{f_{a}}{p} \right) \left( 2E - \partDeriv{f_{a}}{E} \right)^{-1} \,.
	\label{eq:velocity_dEdp}
\end{equation}
In the limit $f_{a} \to 0$, one recovers the special-relativistic expression, $v_{a} = c^2 p / E$.

It follows from \refeq{eq:velocity_dEdp} that particles with different energies will generally propagate at different speeds, implying chromatic (energy-dependent) time differences. If the correction makes the velocity decrease with energy (\emph{subluminal} case, $v_a < c$), higher-energy particles travel more slowly and therefore arrive at the detector \emph{later} than lower-energy ones.  Conversely, if the correction makes the velocity increase with energy (\emph{superluminal} case, $v_a > c$), higher-energy particles propagate faster and arrive \emph{earlier}. 

\refEq{eq:velocity_dEdp} is the phenomenological basis for the search for the speed of particles in \gls{QG} theories, which ultimately leads to one interesting phenomenological signature  of \gls{QG}: energy-dependent time delays~\cite{amelinocamelia1998a, schaefer1999a, ellis2000a, ellis2003a, jacob2008a, rosati2015a}. 
% Another interesting phenomenological consequence of the \gls{MDR} follows immediately from \refeq{eq:mdr_general}: the kinematics of particle interactions are modified, leading to changes in interaction thresholds, which can either be raised or lowered depending on the specific form of $f_{a}(E, \vec{p})$~\cite{coleman1999a, mattingly2005a, liberati2013a, addazi2022a}.

Due to the modified particle velocity in \refeq{eq:velocity_dEdp}, \gls{QG} models with modified dispersion relations often predict energy-dependent (chromatic) time delays. These effects can become particularly significant in astrophysical sources at high redshift, where cosmological distances amplify tiny \acrshort{QG}-scale corrections. 
For massless particles, the standard energy-momentum relation in an expanding universe reads
\begin{equation}
    E(t) = \dfrac{p c}{a(t)} = p c \left( 1 + z(t) \right) \,,
\end{equation}
where $p$ is the \emph{comoving} momentum (a conserved quantity for freely propagating particles), and $a(t)$ is the scale factor of the universe, so that $p / a(t)$ is the \emph{physical} momentum. In \gls{QG} scenarios this relation is modified. For instance, within the \gls{LIV} framework, it can be expanded in powers of $pc / a(t) \Eqg $~\cite{jacob2008a}:  
\begin{equation}
	E = \dfrac{pc}{a(t)} \sqrt{ 1 - \chi_n^\gamma \left( \dfrac{pc}{a(t) E_\text{QG}} \right)^n } \,,
	\label{eq:qg:dt_jp}
\end{equation}
where $\chi_n^\gamma$ is a parameter associated with \gls{LIV}, defined in the context of \refeq{eq:mdr_simple}. 

The corresponding \acrshort{QG}-induced time delay, $\Delta t_\text{QG}$, in a \gls{FLRW} background is given by~\cite{addazi2022a}:  
\begin{equation}
	\Delta t_\text{QG} = \chi_n^\gamma \dfrac{1 + n}{2 H_0} \left( \dfrac{E_0}{E_\text{QG}} \right)^n 
	\int\limits_0^{z_s} \dfrac{(1 + z)^n \, dz}{\sqrt{\Omega_\text{m} (1 + z)^3 + \Omega_\Lambda}} \,,
	\label{eq:delayQG_LIV}
\end{equation}
where $E_0$ is the observed energy, and the cosmological parameters are those described in \refsec{ssec:propagation:cosmology}.  

Beyond the empirical formula by \citet{jacob2008a}, several generalisations of the \gls{FLRW} dispersion relation and corresponding time-delay expressions have been proposed~\cite{li2009a, amelinocamelia2011e, rosati2015a, amelinocamelia2021b, lobo2024b}.

In \gls{DSR}, relative locality effects further modify the energy-momentum relation and introduce additional terms in $\Delta t_\text{QG}$, involving more complex integrals~\cite{amelinocamelia2011e, addazi2022a}. In both \gls{LIV} and \gls{DSR}, the underlying cosmological model plays a central role in quantifying these delays, making them a promising signature of \gls{QG}, especially for high-redshift sources.  

It should be emphasised that the dispersion relation in \refeq{eq:qg:dt_jp} is a simplified ansatz. More complete formulations may yield different predictions for the time delays ($\Delta t_\text{QG}$), which in turn affects the interpretation of observational data.

%%%%%%%%%%%%%%%%%%%%%%%%%%%%%%%%%%%%%%%%%%%%%%%%%%%%%%%%%%%%%%%%%%%%%%%%%%%%%%%
\subsubsection{Neutrino flavour transitions}
\label{sssec:qg:neutrino}

In the \gls{SME}, the leading-order corrections to neutrino propagation arise from effective operators that violate Lorentz invariance and possibly \gls{CPT} symmetry. The effective Hamiltonian for neutrino propagation is
\begin{equation}
	H_{\alpha\beta}(E, \hat{\varrho}) = 
		\dfrac{1}{2 E} (U M^2 U^\dagger)_{\alpha\beta} + \sum\limits_{d \ge 3} E^{d-3}\,\big[a^{(d)}_{\alpha\beta}(\hat{\varrho}) - c^{(d)}_{\alpha\beta}(\hat{\varrho})\big] \, ,
	\label{eq:hamiltonianSME_nu}
\end{equation}
where $\alpha, \beta$ are flavour indices, $U$ is the \acrfull{PMNS} matrix, $M^2$ is the diagonal mass-squared matrix, and $\hat{\varrho}$ is the neutrino propagation direction. \Acrshort{CPT}-odd coefficients ($a^{(d)}$) have opposite signs for neutrinos and anti-neutrinos, whereas \acrshort{CPT}-even ($c^{(d)}$) have the same sign. Hermiticity requires $a^{(d)}=a^{(d)\dagger}$ and $c^{(d)}=c^{(d)\dagger}$ (in flavour space).

Anisotropic coefficients produce sidereal variations in the event rate, while isotropic ones induce energy-dependent distortions of the oscillation pattern~\cite{kostelecky2004a, kostelecky2012a, kostelecky2021a}. At multi-TeV energies and above, atmospheric and astrophysical neutrinos probe operators up to $d\sim 10$, constraining Planck-suppressed LIV terms~\cite{icecube2018a,icecube2020a}.

Direction dependence and the notion of a preferred frame enter the equation through the background-tensor projections, $a^{(d)}(\hat{\varrho})$ and $c^{(d)}(\hat{\varrho})$, which can be expanded in spherical harmonics:
\begin{equation}
	a^{(d)}_{\alpha\beta}(\hat{\varrho}) = \sum_{jm} Y_{jm}(\hat{\varrho}) \, a^{(d)}_{\alpha\beta,(jm)} 
	\quad\quad \text{and} \quad\quad
	c^{(d)}_{\alpha\beta}(\hat{\varrho}) = \sum_{jm} Y_{jm}(\hat{\varrho}) \, c^{(d)}_{\alpha\beta,(jm)} \,,
\end{equation}
in a given coordinate system, usually the celestial equatorial frame centred at the Sun.
The isotropic ($j = 0$) components are conventionally denoted by a ring on top of the symbol, $\mathring{a}^{(d)}_{\alpha\beta}$ and $\mathring{c}^{(d)}_{\alpha\beta}$, for the monopole term ($Y_{00} = 1/\sqrt{4\pi}$).

A natural question that arises is how the tensors $a$ and $c$ relate to \glspl{MDR} like those described in \refsec{sssec:qg:mdr}. For a flavour eigenstate $\alpha$, the neutrino and anti-neutrino \glspl{MDR} implied by the \gls{SME} Hamiltonian (\refeq{eq:hamiltonianSME_nu}) are, to leading order in Lorentz violation,
\begin{equation}
	\begin{aligned}
		&E_\nu &\simeq
			pc + \dfrac{m_\alpha^2 c^3}{2p} + \sum_{\substack{d \ge 3 \\ d\ \text{odd}}} (pc)^{d-3} \, \mathring{a}_{\alpha\alpha}^{(d)} - \sum_{\substack{d \ge 4 \\ d\ \text{even}}} (pc)^{d-3} \, \mathring{c}_{\alpha\alpha}^{(d)} \;, \\
		&E_{\bar{\nu}} &\simeq 
			pc + \dfrac{m_\alpha^2 c^3}{2p} - \sum_{\substack{d \ge 3 \\ d\ \text{odd}}} (pc)^{d-3} \, \mathring{a}_{\alpha\alpha}^{(d)} - \sum_{\substack{d \ge 4 \\ d\ \text{even}}} (pc)^{d-3} \, \mathring{c}_{\alpha\alpha}^{(d)} \;,
	\end{aligned}
	\label{eq:energySME_nu}
\end{equation}
where $m_\alpha$ is the effective mass\footnote{Technically, the notation $m_\alpha$ is a shorthand for the diagonal contribution of the matrix $U M^2 U^\dagger$ in flavour space in the ultrarelativistic limit; flavour eigenstates do not, in general, correspond to definite mass eigenstates.} of the flavour eigenstate $\alpha$. In isotropic cases, \refeq{eq:energySME_nu} reduces to a momentum-power series similar to \refeq{eq:mdr_series_iso}. In this case, anisotropic terms would act like direction-dependent refractive indices.

\section{Astrophysical constraints}
\label{sec:constraints}

In this section, I discuss a few examples of constraints on \gls{QG} effects derived from the propagation of high-energy astrophysical messengers, namely photons, \glspl{UHECR}, and neutrinos, considering specific phenomenological observables. When relevant, I address the caveats and limitations of these constraints, as well as possible improvements and future directions.

%%%%%%%%%%%%%%%%%%%%%%%%%%%%%%%%%%%%%%%%%%%%%%%%%%%%%%%%%%%%%%%%%%%%%%%%%%%%%%%
%%%%%%%%%%%%%%%%%%%%%%%%%%%%%%%%%%%%%%%%%%%%%%%%%%%%%%%%%%%%%%%%%%%%%%%%%%%%%%%
\subsection{Photon propagation}
\label{ssec:photon}

Several constraints on \gls{QG} effects have been derived from observations of high-energy photons, particularly gamma rays, focusing on modifications to the energy spectrum due to altered interaction thresholds and cross sections. One of the most common processes considered is pair production, where a high-energy photon interacts with a low-energy background photon to produce an electron-positron pair, as described in \refsec{sssec:propagation:interactions:photons}.

Unless otherwise stated, the constraints from this section assume a modified dispersion relation of the form of \refeq{eq:mdr_simple}, possibly with species-dependent coefficients $\chi_n^i$ and a common \gls{QG} energy scale $\Eqg = \Epl$.

%%%%%%%%%%%%%%%%%%%%%%%%%%%%%%%%%%%%%%%%%%%%%%%%%%%%%%%%%%%%%%%%%%%%%%%%%%%%%%%
\subsubsection{Forbidden processes}
\label{ssec:photon:newProcesses}

Many constraints on \gls{LIV} have been derived invoking the new processes allowed under \gls{LIV} and forbidden in standard physics, such as photon decay, photon splitting, and vacuum Cherenkov radiation, as discussed in \refsec{sssec:qg:newProcesses}.

The \gls{HAWC} Collaboration derived a very stringent constraint on \gls{LIV} based on observations of at least four different sources of Galactic gamma rays of energy $E \gtrsim 100 \; \text{TeV}$. The bounds obtained based on photon decay were $\chi_1^\gamma < 5.5 \times 10^{-4}$ and $\chi_2^\gamma < 2.3 \times 10^{10}$, at a 95\% C.L.~\cite{hawc2020b}. 
They also performed a similar analysis for each of the sources considering the splitting of a photon into three (or more) photons. The strongest limit obtained was $\chi_2^\gamma < 1.0 \times 10^{8}$. These limits assume photon-only \gls{LIV}, i.e., $\chi_n^e = 0$.

Several constraints exist on \gls{LIV} in the electron sector from observations of the Crab Nebula~\cite{jacobson2003b, jacobson2006a, maccione2007a, liberati2012a, rubtsov2017a, li2022c}, considering vacuum Cherenkov and synchrotron emission. The most stringent ones are $\chi_1^e < 1.3 \times 10^{-7}$~\cite{li2022c}.

%%%%%%%%%%%%%%%%%%%%%%%%%%%%%%%%%%%%%%%%%%%%%%%%%%%%%%%%%%%%%%%%%%%%%%%%%%%%%%%
\subsubsection{Universe's transparency}
\label{ssec:photon:transparency}

Several constraints have been derived based on the attenuation of high-energy photon fluxes due to pair production with background photons, such as those from the \gls{EBL} and \gls{CMB}. Stringent bounds using several gamma-ray sources were derived in \citeref{guedeslang2019a} using 111 energy spectra of 38 different sources. The derived \gls{LIV} coefficients\footnote{In the literature, it is more common to find constraints on the energy scale $\Eqg$. However, throughout this review, I opted for the usage of species-dependent coefficients and a single \gls{QG} scale presumed to be common to all particles. Mathematically, both formulations are obviously equivalent. However, if there is indeed a \gls{QG} energy scale $\Eqg$, possible fine-tuning~\cite{sloan2020a} of some coefficients ($\chi_n$) for certain particle species could be hinting towards an even more fundamental theory.}, at a $3\sigma$ confidence level, are $\chi_1^\gamma > -0.13$ and $\chi_2^\gamma > -5.2 \times 10^{13}$ for an \gls{MDR} of the form of \refeq{eq:mdr_simple}, assuming $\Eqg = \Epl$. The H.E.S.S. Collaboration derived similar limits using the blazar Mrk~501 during a flaring state in 2014~\cite{hess2019a}, obtaining $\chi_1^\gamma > -0.46$ and $\chi_2^\gamma > -2.4 \times 10^{14}$ at a $95\%$ confidence level. Note that both of these limits are for the subluminal case ($\chi_n^\gamma < 0$), as this is the scenario that leads to an increase in the pair-production threshold, allowing more high-energy photons to reach Earth. Moreover, they considered modifications to the photon sector only, thus $\chi_n^e = 0$. But according to equations~\ref{eq:sThr_qg_pp} and~\ref{eq:eThr_qg_pp}, the pair-production thresholds depend on the combination $\left( \frac{\chi_{n}^{e}}{2^{n}} - \chi_{n}^{\gamma} \right)$, which limits the generality of these results.

An event of great interest that served as a testbed for \gls{QG} effects was the brightest-ever \gls{GRB}, GRB~221009A~\cite{lesage2023a, lhaaso2023a, lhaaso2023b, hess2023b, burns2023a}. At first, \gls{LHAASO} reported the detection of photons with energies up to $18 \; \text{TeV}$, which was considerably reduced when the results were finally published~\cite{lhaaso2023a, lhaaso2023b}. Since this object was located at a redshift of $z \approx 0.15$, it is extremely unlikely that these particles would have reached Earth due to attenuation from pair production with the \gls{EBL}. Immediately after the original announcement, several authors~\cite{finke2023a, li2023a, piran2024a} derived limits on \gls{LIV}, although a few explanations not involving new physics were proposed~\cite{alvesbatista2022a, das2023a, mirabal2023a, he2024a}. A detailed analysis was performed by the \gls{LHAASO} Collaboration~\cite{lhaaso2024f}, who derived the following bounds: $\chi_1^\gamma > -0.1$ and $\chi_2^\gamma > -2.7 \times 10^{14}$, at a $95\%$ confidence level, again assuming $\Eqg = \Epl$ and $\chi_n^e = 0$. Interestingly, the experiment Carpet-3 reported the detection of a photon-like event with an energy of approximately $300 \; \text{TeV}$~\cite{carpet2025a}, only a few hours after the burst, consistent with the direction of this \gls{GRB} within the angular resolution ($4.7^\circ$, 90\% C.L.). If confirmed, this would call for explanations beyond standard physics, including \gls{LIV}~\cite{ofengeim2025b, song2025c}.

\myParagraph{A full treatment of electromagnetic cascades is needed}
The widely-used \refeq{eq:fluxObserved} only takes into account pair production, such that photons are absorbed, electron-positron pairs are created, but no other processes are considered. But \textit{what is the fate of those electron-positron pairs?}
In reality, they too can interact with background photons via inverse Compton scattering, generating secondary emission (see \refsec{sssec:propagation:interactions:electrons}). The secondary photons produced in this way can themselves undergo pair production, creating an \emph{electromagnetic cascade}. The relevance of these secondary photons depends, among other factors, on the spectrum of the emitted high-energy photons. If this information is unavailable, as is often the case, \refeq{eq:fluxObserved} provides a reasonable approximation for the observed flux at the highest energies where pair production dominates, but it may underestimate the flux at lower energies where cascade photons contribute significantly. That could affect constraints based on GeV observations, i.e., the energy range probed by Fermi-LAT~\cite{fermi2009a}. 

The treatment of electromagnetic cascades is rather complex. To my knowledge, \citet{abdalla2018a} were the first to investigate the possible role of inverse Compton scattering in the gamma-ray spectrum in the presence of \gls{LIV}. They argued that this effect would likely not be significant enough at sub-PeV energies. Nevertheless, they did not perform a full analysis, which would require Monte Carlo simulations of electromagnetic cascades with \gls{LIV}.

\myParagraph{Monte Carlo simulations are the way forward} A recent advance was presented in \citeref{saveliev2023a} --- the code LIVpropa. It is a plugin for CRPropa~\cite{alvesbatista2016a, alvesbatista2022a}, which enables the simulation of electromagnetic cascades with \gls{LIV} effects. This is, to my knowledge, the first public Monte Carlo code that enables full numerical simulations of electromagnetic cascades including \gls{LIV} effects. Previous works often relied on simplified analytical estimates or semi-analytical models that only considered the primary interaction (pair production) and neglected the subsequent cascade development.

\begin{figure}[htb]
    \centering
    \includegraphics[width=0.495\textwidth]{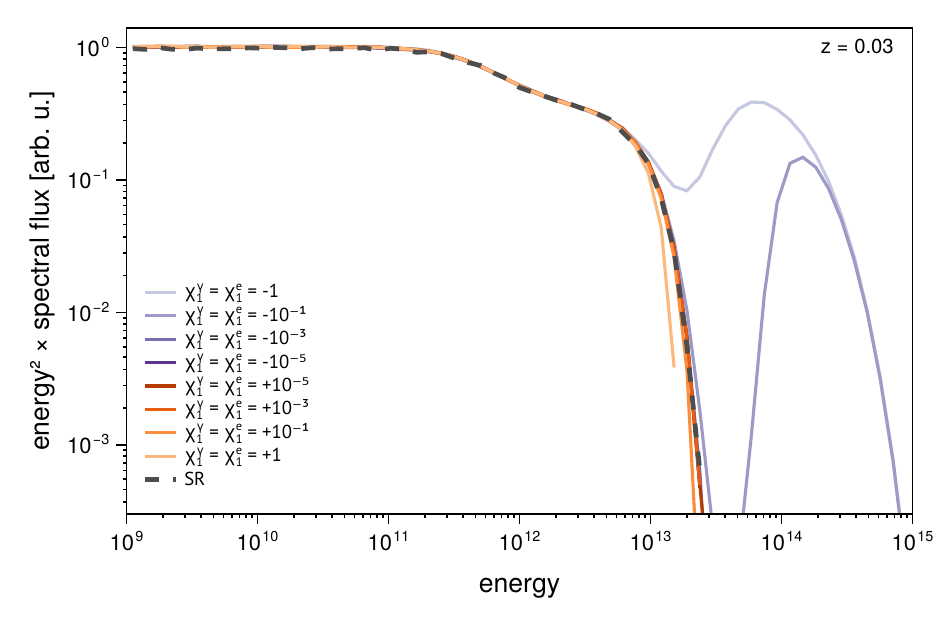}
    \includegraphics[width=0.495\textwidth]{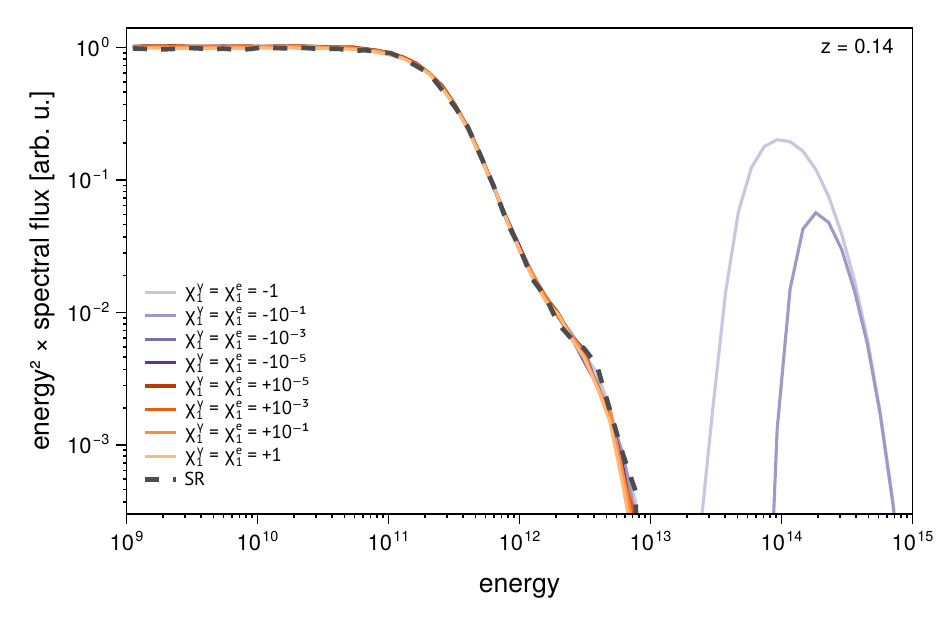}
    \caption{Gamma-ray fluxes expected at Earth, assuming \gls{LIV} with the parameters indicated in the legend. The left panel depicts a source at redshift $z=0.03$, and the right one depicts a source at $z=0.14$, which correspond to the blazars Mrk~421 and 1ES~0229+200, respectively. Shades of orange represent the superluminal case, whereas shades of purple correspond to the subluminal case. The dashed line show the Lorentz-invariant case. Breit-Wheeler pair production and inverse Compton scattering with the \gls{CMB} and the \gls{EBL} (model from \citeref{saldanalopez2021a}) are taken into account, alongside photon decay and vacuum Cherenkov radiation. Figure adapted from \citeref{saveliev2024a}.}
    \label{fig:livpropa_sims}
\end{figure}

LIVpropa was used in \citeref{saveliev2024a} to investigate the impact of \gls{LIV} on the propagation of high-energy gamma rays from distant astrophysical sources. \refFig{fig:livpropa_sims} shows the results of these detailed simulations for two sources, the blazars 1ES~0229+200 and Mrk~421, located at redshifts $z=0.14$ and $z=0.030$, respectively. The simulations consider a simple power-law spectrum with a hard cut-off at 1~PeV, and include processes such as pair production and inverse Compton scattering off the \gls{CMB} and \gls{EBL}, as well as photon decay and vacuum Cherenkov radiation.

The results shown in \reffig{fig:livpropa_sims} are rather remarkable because they include in the same simulation processes such as vacuum Cherenkov emission and photon decay (see \refsec{sssec:qg:newProcesses}), which are usually treated separately. Therefore, this work provides what is arguably the most complete and self-consistent treatment to date of \gls{LIV} in the context of high-energy gamma-ray propagation. 

\myParagraph{Are Lorentz-violating cross sections well known?} Uncertainties in the cross section for pair production due to \gls{QG} effects can significantly impact the interpretation of gamma-ray observations. \citet{carmona2024b} recently investigated how different treatments of the pair-production cross section affect the predicted attenuation of high-energy gamma rays traveling through the intergalactic medium. They compared various approximations, some preserving the Breit-Wheeler form of the cross section with modified kinematics, and another one deriving the cross section from first principles within an \gls{EFT} framework. They found that the choice of cross section model can lead to substantial differences in the predicted gamma-ray fluxes, especially at energies near the pair-production threshold.

\myParagraph{An example in the context of \acrshort{DSR}} An interesting investigation of the impact of \glspl{MDR} in the context of \gls{DSR} was done by \citet{carmona2022a}. They consider the propagation of high-energy photons from distant sources, taking into account not only modified dispersion relations but also altered composition laws. Following the discussion presented in \refsec{sssec:qg:compositionLaws}, they computed mean free paths (\refeq{eq:mfp}) in two ways: with the kinematics perceived by the high-energy photons, and also as seen by the background photons. They showed that this choice can lead to significantly different predictions for the attenuation of gamma-ray fluxes. In particular, in one case the universe is more transparent to high-energy photons, while in the other case it is less transparent. It is, however, unclear how to choose or combine these two solutions.

%%%%%%%%%%%%%%%%%%%%%%%%%%%%%%%%%%%%%%%%%%%%%%%%%%%%%%%%%%%%%%%%%%%%%%%%%%%%%%%
%%%%%%%%%%%%%%%%%%%%%%%%%%%%%%%%%%%%%%%%%%%%%%%%%%%%%%%%%%%%%%%%%%%%%%%%%%%%%%%
\subsubsection{Time-of-flight effects}
\label{ssec:photon:time}

Several works have derived constraints on \gls{QG} effects based on time-of-flight measurements of high-energy photons from distant astrophysical sources, such as \glspl{GRB} and blazars~\cite{amelinocamelia1998a, ellis1999a, ellis2003a, magic2008b, hess2011a, hess2019a, hess2023a, lhaaso2023b}. The basic idea is that if \gls{QG} effects lead to an energy-dependent speed of light, then photons of different energies emitted simultaneously from a distant source would arrive at Earth at different times.

\myParagraph{Bounds from transient sources} One of the first constraints of this kind was derived in \citeref{biller1999a}: $\chi_1^\gamma > - 3.05 \times 10^{3}$. Several subsequent works improved upon this limit~\cite{magic2017a, hess2019a,  magic2020c}, especially using \gls{GRB} observations. Notably, Fermi-LAT observations of GRB~090510 led to some of the most stringent limits: $-0.55 < \chi_1^\gamma < 0.31$ and $- 9.3 \times 10^{16} < \chi_2^\gamma < 1.7 \times 10^{17}$ at a $95\%$ confidence level~\cite{vasileiou2013a}. 

Methodologically, those bounds combined three complementary techniques: limits on total dispersion, dispersion-cancellation, and parametric likelihood fits, with explicit treatment of intrinsic lags. More recently, the detection of GRB~190114C by MAGIC~\cite{magic2019a} enabled competitive limits on $\chi_2^\gamma$  after careful control of source evolution systematics~\cite{magic2020c}. Several independent analyses constrained Lorentz violation using observations of the extraordinary GRB~221009A (the ``B.O.A.T.'')~\cite{li2023a, finke2023a, zhu2023a, piran2024a, lhaaso2024a}, although the treatment of modified thresholds, discussed in \refsec{sssec:qg:modifiedThresholds}, has to be taken into account when interpreting these results.

Short-duration \gls{AGN} flares can also constrain \glspl{MDR}. The MAGIC Collaboration introduced common analysis methods when analysing observations of Mrk~501~\cite{magic2008b}, which were complemented by H.E.S.S.'s observations of PKS~2155$-$304~\cite{hess2011a}. Novel statistical techniques and improved statistics have led to progressively better limits over time, in particular in the context of \gls{AGN} flares like Mrk~421~\cite{hess2019c}.

\myParagraph{Multi-instrument analyses} An interesting effort by \citet{bolmont2022a} combined data from the three operating \glspl{IACT} -- H.E.S.S., MAGIC, and VERITAS -- to derive joint constraints on \gls{LIV}. By combining observations of several objects, together with a rigorous treatment of uncertainties, these will likely become the most robust limits based on \gls{IACT} observations, until the \gls{CTAO}~\cite{cta2019a} starts to operate, which will then have unprecedented sensitivity to \gls{LIV} effects~\cite{cta2021b}. 

Nevertheless, the statistical treatment of the data in searching for time lags is rather intricate, and different methods can lead to different results. A review of various statistical techniques used in \gls{QG} studies with \glspl{IACT} can be found in \citeref{terzic2021a}.

\myParagraph{\acrshort{DSR} studies} Given the non-trivial nature of the composition laws of \gls{DSR} (see \refsec{sssec:qg:compositionLaws}), it is not straightforward to predict time delays based solely on the modified dispersion relation. \citet{amelinocamelia2011a} investigated this issue in detail, showing that while one might naively expect energy-dependent time delays due to modified photon velocities, time delays may not be as pronounced as one might think when $\Eqg \gtrsim \Epl$, given the interplay between modified dispersion relations and deformed translation symmetries. In fact, in some realisations of \gls{DSR}, time lags might be zero even if the dispersion relation is modified. This raises the question of which observables are truly sensitive to \gls{DSR} effects, and whether time-of-flight measurements are the most suitable probes for this class of models.

%%%%%%%%%%%%%%%%%%%%%%%%%%%%%%%%%%%%%%%%%%%%%%%%%%%%%%%%%%%%%%%%%%%%%%%%%%%%%%%
%%%%%%%%%%%%%%%%%%%%%%%%%%%%%%%%%%%%%%%%%%%%%%%%%%%%%%%%%%%%%%%%%%%%%%%%%%%%%%%
\subsection{UHECR propagation}
\label{ssec:uhecr:propagation}

%%%%%%%%%%%%%%%%%%%%%%%%%%%%%%%%%%%%%%%%%%%%%%%%%%%%%%%%%%%%%%%%%%%%%%%%%%%%%%%
\subsubsection{The GZK effect} 

Much has been speculated about how \gls{QG} effects could manifest in the propagation of \glspl{UHECR}~\cite{kirzhnits1971a, gonzalezmestres1998a}. Historically, following the initial reports from the AGASA experiment claiming the non-observation of a spectral cut-off~\cite{agasa1995a, agasa1998a}, many works explored how \gls{QG} effects could affect \gls{UHECR} interactions~\cite{coleman1999a, kifune1999a, bertolami2000a, aloisio2000a, ellis2001a, amelinocamelia2001a, jacobson2002a, aloisio2003a}, which could prevent the onset of the \gls{GZK} effect, thus explaining the AGASA observations (see \refsec{sssec:propagation:interactions:crs}).

There have also been some studies in the context of \gls{DSR}. Ref.~\cite{torri2020a} performs simulations of \gls{UHECR} propagation considering \gls{MDR} and modified composition laws, as discussed in \refsec{sssec:qg:compositionLaws}. They show that the expected \gls{UHECR} spectrum at Earth can be significantly altered depending on the choice of composition law, similar to what was found for high-energy photons in \citeref{carmona2022a}.

% The observed spectral suppression was prematurely attributed to the \gls{GZK} effect by many authors and by HiRes~\cite{hires2008a}, whereas Auger~\cite{auger2008a} did not commit to a physical interpretation. A necessary condition for the suppression to be the \gls{GZK} effect is a primarily protonic composition at the highest energies, which does not seem to be the case according to current observations (see, e.g., refs.~\cite{alvesbatista2019d, anchordoqui2019a, coleman2023a} for reviews). Many of the constraints on Lorentz symmetry using modified interaction thresholds in \glspl{UHECR} overlook this requirement, such that the limits derived in this way lack significance. Therefore, I will not discuss them here.

%%%%%%%%%%%%%%%%%%%%%%%%%%%%%%%%%%%%%%%%%%%%%%%%%%%%%%%%%%%%%%%%%%%%%%%%%%%%%%%
\subsubsection{Phenomenological fits}

Some works did take into account the actual \gls{UHECR} composition. \citet{saveliev2011a} were one of the first to study the effects of \gls{LIV} on the propagation of nuclei, focusing on nuclear photodisintegration. While they did not derive explicit limits on \gls{LIV} parameters, they did show that the presence of \gls{LIV} could significantly alter the expected \gls{UHECR} spectrum and composition at Earth, and under which conditions. Moreover, they considered additional processes, such as spontaneous decay and vacuum Cherenkov emission, which are forbidden in \gls{SR}, but can become kinematically allowed in the presence of \gls{LIV}.

The Pierre Auger Collaboration~\cite{auger2022a} has recently investigated the phenomenology of \gls{LIV} in the hadronic sector considering that \glspl{UHECR} are nuclei. By performing a combined fit of the energy spectrum and the distribution of the depth of the shower maximum ($X_{\text{max}}$) measured at the Pierre Auger Observatory, the impact of \gls{LIV} on the relevant interactions, including photodisintegration and photoproduction of pions, was studied, for a given astrophysical scenario of \gls{UHECR} sources, assuming an \gls{MDR} like \ref{eq:mdr_simple}. Here the definitions are such that $\chi^{(a)}_n = \chi^{p}_n = \chi^{\pi}_n / 2 = A^n \chi^{A}_n$, where the superscripts $p$, $\pi$, and $A$ refer to protons, pions, and nuclei, respectively. The best-fit values set limits of $\chi_0^p < 10^{-19}$, $\chi_1^p < 1.2 \times 10^{-10}$, and $\chi_2^p < 0.149$, at a $5\sigma$ confidence level. However, the quality of the fit including \gls{LIV} is worse than the Lorentz-invariant case, such that the standard scenario is preferred if the astrophysical model for \gls{UHECR} sources is true --- which is unlikely to be correct, given the oversimplified assumptions: a uniform distribution of isoluminous sources with a power-law spectrum and a rigidity-dependent exponential cut-off (see \citeref{alvesbatista2025b} for a discussion on the limitations of these combined fits).

%%%%%%%%%%%%%%%%%%%%%%%%%%%%%%%%%%%%%%%%%%%%%%%%%%%%%%%%%%%%%%%%%%%%%%%%%%%%%%%
\subsubsection{Cosmogenic particles}
\label{sssec:uhecr:cosmogenic}

The flux of cosmogenic neutrinos and gamma rays produced during the propagation of \glspl{UHECR} is sensitive to \gls{QG} effects~\cite{maccione2008b, mattingly2010a, scully2011a, gorham2012a, auger2022a, reyeshung2023b}. In fact, it can be argued that cosmogenic particles are among the most sensitive probes of \gls{LIV} in the hadronic sector, albeit indirectly. This is because even tiny modifications to the interaction thresholds can lead to significant changes in the expected fluxes of cosmogenic neutrinos and photons.

Recently, the Pierre Auger Collaboration~\cite{auger2022a} performed a comprehensive analysis of the expected fluxes of cosmogenic photons in the presence of \gls{LIV}, considering different astrophysical scenarios for \gls{UHECR} sources. The results depend strongly on the assumed mass composition of \glspl{UHECR} at the highest energies, and no constraints are possible if the fraction of protons is negligible beyond $10^{19} \; \text{eV}$, as suggested by current data. 
However, for an alternative scenario in which approximately 31\% of the total flux above $10^{18.75} \; \text{eV}$ is composed of protons, it is possible to obtain constraints on \gls{LIV} parameters in the electromagnetic sector. Assuming the \gls{MDR}  of \refeq{eq:mdr_series_iso} truncated at order $n=2$, and $\Eqg = \Epl$, the resulting limits are $\chi_0^\gamma > -10^{-21}$, $\chi_1^\gamma > - 10^{-12}$, and $\chi_2^\gamma > - 0.015$. Note that these results were derived under the assumption that the cross section is modified only kinematically, i.e., the functional form of the cross section remains the same as in \gls{SR}, but with modified thresholds (see \refsec{sssec:qg:modifiedThresholds}).

In \citeref{reyeshung2023b}, the authors investigated the impact of \gls{LIV} on the fluxes of cosmogenic neutrinos. The neutrinos were produced mainly through photoproduction of pions and neutron decays. During propagation, they can undergo non-standard processes (see \refsec{sssec:qg:newProcesses}), namely neutrino charged-lepton emission and neutrino splitting. It is not possible to derive strong constraints on \gls{LIV} parameters in the neutrino sector from current data, given the sensitivity of existing experiments. However, with the expected sensitivity of future detectors like
\gls{GRAND}~\cite{grand2020a} or IceCube-Gen2~\cite{icecubegen22021a}, this method is a promising way to set stringent limits on \gls{LIV} in the neutrino sector.

%%%%%%%%%%%%%%%%%%%%%%%%%%%%%%%%%%%%%%%%%%%%%%%%%%%%%%%%%%%%%%%%%%%%%%%%%%%%%%%
%%%%%%%%%%%%%%%%%%%%%%%%%%%%%%%%%%%%%%%%%%%%%%%%%%%%%%%%%%%%%%%%%%%%%%%%%%%%%%%
\subsection{Neutrino propagation}
\label{ssec:neutrino}

%%%%%%%%%%%%%%%%%%%%%%%%%%%%%%%%%%%%%%%%%%%%%%%%%%%%%%%%%%%%%%%%%%%%%%%%%%%%%%%
\subsubsection{Time-of-flight analyses}
\label{ssec:neutrino:time}

Several works have derived constraints on \gls{QG} effects based on time-of-flight measurements of high-energy neutrinos from distant astrophysical sources, such as \glspl{GRB} and blazars~\cite{amelinocamelia1998a, ellis1999a, ellis2003a, fermi2009b, icecube2018b, icecube2019a, icecube2021a}. The basic idea is similar to that for photons (see \refsec{ssec:photon:time}): if \gls{QG} effects lead to an energy-dependent speed of neutrinos (see \refeq{eq:velocity_dEdp}), then neutrinos of different energies emitted simultaneously from a distant source would arrive at Earth at different times. By measuring the arrival times of neutrinos with different energies, one can set limits on the parameters characterising the \gls{QG}-induced modifications to the neutrino dispersion relation.

\myParagraph{Constraints based on flaring sources} After the strong evidence for high-energy astrophysical neutrinos from an extragalactic source, the blazar TXS 0506+056~\cite{icecube2018a}, many works explored the potential of these observations to constrain \gls{QG} effects based on time-of-flight measurements~\cite{laha2019a, ellis2019b, wei2019b, wang2020c}. Some of the most stringent bounds, obtained using \refeq{eq:delayQG_LIV} for an \gls{MDR} like \refeq{eq:mdr_simple}, are $\chi_1^\nu < 3.8 \times 10^{3}$ and $\chi_2^\nu < 1.5 \times 10^{16}$. 

Recently, \citet{amelinocamelia2023a} performed an analysis of several neutrino-\acrshort{GRB} associations, looking for possible \gls{QG}-induced time delays, building on their previous works~\cite{amelinocamelia2017b, huang2018b, huang2019c}. They considered neutrinos with  $E \gtrsim 60 \; \text{TeV}$. Their analysis distinguishes between neutrinos arriving ``early'' (before the associated \gls{GRB}) and ``late'' (after the \gls{GRB}). Out of the ten \glspl{GRB} considered, only one of them had a measured redshift; for the others, they assumed typical values based on known \gls{GRB} distributions. They claim evidence for a correlation between neutrino energy and time delay, consistent with a linear modification to the neutrino dispersion relation (see \refeq{eq:mdr_simple} with $n=1$). A similar analysis was performed by \citet{huang2018b, huang2019c}, who also discussed in detail the possible role of neutrino--anti-neutrino asymmetry in \gls{CPT}-odd \gls{LIV} scenarios.

While this idea is indeed interesting, there are several caveats to be considered. Firstly, the lack of distance information for nine out of the ten \glspl{GRB} analysed introduces large errors. Secondly, the associations between neutrinos and \glspl{GRB} are not firmly established, as the angular uncertainties of the neutrino events are often large. Finally, any claim of \acrshort{QG}-induced time-of-flight effects must grapple with the challenge of disentangling these from intrinsic source effects and propagation effects. Nevertheless, with a larger sample and with reliable distance measurements, this approach could indeed be interesting for future studies.

\myParagraph{Interplay with interaction thresholds}
An interesting analysis by \citet{carmona2024a} examined the interplay between neutrino time-of-flight anomalies and neutrino decay rates in the presence of \gls{LIV}. They show that if neutrinos exceed a certain energy threshold, then they could decay via one of the channels described in \refsec{sssec:qg:newProcesses} faster than they can reach Earth from distant sources. Therefore, any time-of-flight analysis for neutrinos should also include these processes to ensure consistency.

\myParagraph{\Acrshort{DSR} signatures}
A complementary \gls{DSR} signature that is studied in the context of high-energy neutrinos is \emph{dual lensing} -- tiny, energy-dependent apparent angular offsets due to momentum-space curvature~\cite{amelinocamelia2016a, amelinocamelia2017a}. \citeRef{laha2019a} used IceCube observations of TXS~0506+056 to set an order-of-magnitude bound on such effects at the Planck scale, obtaining $\chi_1 \lesssim 1000$.

%%%%%%%%%%%%%%%%%%%%%%%%%%%%%%%%%%%%%%%%%%%%%%%%%%%%%%%%%%%%%%%%%%%%%%%%%%%%%%%
%%%%%%%%%%%%%%%%%%%%%%%%%%%%%%%%%%%%%%%%%%%%%%%%%%%%%%%%%%%%%%%%%%%%%%%%%%%%%%%
\subsubsection{Modified thresholds}
\label{sssec:neutrino:thresholds}

The interest in Lorentz-breaking in the neutrino sector increased in the early 2010s when OPERA reported a superluminal neutrino detection, which turned out to be a fluke~\cite{opera2012a, opera2013a}. Several works employed the Coleman-Glashow \gls{LIV} framework~\cite{coleman1999a} to derive constraints on superluminal neutrinos in the following years. There were also works employing a different approach, focusing on \gls{DSR}~\cite{amelinocamelia2012c}. For a review, see \citerefs{stecker2017a, torri2024a, li2025c}.

When IceCube first reported PeV-scale neutrinos~\cite{icecube2013a, icecube2013b}, it was quickly realised that if these neutrinos were superluminal, they would lose energy very rapidly primarily via charged-lepton pair emission (also known as vacuum pair emission, VPE), $(\nu \to \nu\,e^+e^-$; see \refsec{sssec:qg:newProcesses})~\cite{coleman1999a, cohen2011a}. This process has a threshold energy that implies a spectral cut-off, which was not observed, thus leading to constraints~\cite{borriello2013a, stecker2015a}. Another process that can lead to energy loss for superluminal neutrinos is neutrino splitting, $\nu \to \nu\nu\bar{\nu}$~\cite{carmona2011a, somogyi2019a}. The most stringent bounds combining both processes are $\chi_1^\nu < 1.6 \times 10^{-6}$ and $\chi_2^\nu < 9.8 \times 10^{6}$~\cite{carmona2019a}.

\myParagraph{The Glashow resonance}
At high energies, the Glashow resonance ($\bar\nu_e + e^- \to W^-$) at $E \simeq 6.3 \; \text{PeV}$ provides a sensitive probe of energy-dependent kinematics susceptible to Lorentz-breaking changes. Early suggestions that the non-observation of such events could indicate \acrshort{LIV}-induced shifts in the resonance~\cite{tomar2015a} were rendered obsolete by IceCube's detection of a Glashow resonance event~\cite{icecube2021d}, which confirmed the \gls{SM} threshold within uncertainties.

%%%%%%%%%%%%%%%%%%%%%%%%%%%%%%%%%%%%%%%%%%%%%%%%%%%%%%%%%%%%%%%%%%%%%%%%%%%%%%%
\subsubsection{Neutrino flavours and oscillations}
\label{sssec:neutrino:flavour}

\myParagraph{\Acrshort{LIV} constraints} Neutrinos produced in astrophysical sources carry a flavour composition shown in \reftab{tab:neutrinoFlavourFrac}. \Gls{QG} effects modify the flavours in an energy-dependent (and possibly direction-dependent) way, causing departures from the flavour composition expected from standard oscillations. Thus, measurements of the flavour composition at Earth can be used to probe \gls{QG} effects, a topic extensively discussed in the literature~\cite{brustein2002a, beacom2003a, hooper2005a, arguelles2015a, bustamante2019b}.

The IceCube Collaboration has used high-energy atmospheric and astrophysical neutrinos to set the most stringent limits to date on several \acrshort{QG}-induced effects that can affect neutrino flavour propagation, including anomalous decoherence and \gls{LIV} within the \gls{SME} framework (see \refsec{sssec:qg:neutrino}). No evidence for such effects has been found in the data so far~\cite{icecube2024b}. Four types of models were considered, each affecting the flavour composition in a distinct way, considering \gls{LIV} of orders $n = \{0, 1, 2, 3\}$, as defined in \refeq{eq:mdr_simple}.  For $n < 3$, the results place strong bounds on \gls{QG}, pushing the limits beyond the Planck scale ($\Eqg > \Epl$). 

In a detailed analysis using 7.5~years of high-energy starting events collected by IceCube, \citet{telalovic2025a} carried out the first study of the \emph{directional flavour composition} of astrophysical neutrinos, searching for anisotropies that could indicate direction-dependent \gls{QG} effects such as \gls{LIV}. They found no significant evidence for flavour anisotropy and placed improved constraints on flavour-dependent directional effects, thereby strengthening existing limits on \gls{LIV}-type models that predict different propagation for different flavours along different sky directions.

In a follow-up work, \citet{telalovic2025b} performed a remarkable analysis building on the previous one. They started by explicitly interpreting the results within the framework of the \gls{SME}. Then they derived quantitative limits on a broad set of flavour-dependent \gls{LIV} coefficients for operator dimensions between $d=2$ and $d=8$. They found no significant evidence for directional flavour anomalies, which allowed them to set upper limits on hundreds of \gls{LIV} parameters. Some of these bounds were derived for the first time, and the obtained limits are orders of magnitude better than previous constraints. These results strongly reinforce Lorentz invariance in the high-energy neutrino sector and substantially reduce the allowed parameter space for flavour-dependent \gls{LIV} effects.

% %%%%%%%%%%%%%%%%%%%%%%%%%%%%%%%%%%%%%%%%%%%%%%%%%%%%%%%%%%%%%%%%%%%%%%%%%%%%%%%
% %%%%%%%%%%%%%%%%%%%%%%%%%%%%%%%%%%%%%%%%%%%%%%%%%%%%%%%%%%%%%%%%%%%%%%%%%%%%%%%

%%%%%%%%%%%%%%%%%%%%%%%%%%%%%%%%%%%%%%%%%%%%%%%%%%%%%%%%%%%%%%%%%%%%%%%%%%%%%%%
%%%%%%%%%%%%%%%%%%%%%%%%%%%%%%%%%%%%%%%%%%%%%%%%%%%%%%%%%%%%%%%%%%%%%%%%%%%%%%%
\subsection{Constraints from air showers}
\label{ssec:eas}

% \myParagraph{\acrshort{LIV} in air showers.}
% The analysis by the Auger Collaboration~\cite{auger2022a}, while the most detailed one to date, does not account for \acrshort{LIV}-induced changes in the physics of air showers. The processes involved in the detection of cosmic messengers, described in \refsec{sec:measuring}, could also be affected by \gls{LIV}, which may impact the interpretation of the data. A complete analysis should include these effects as well, as noted by \citet{antonov2001a}.

In recent years, the search for \gls{LIV} in \glspl{EAS} has steadily progressed~\cite{antonov2001a, dedenko2003a, diaz2016a, rubtsov2017a, klinkhamer2017a, duenkel2021a, duenkel2023a, risse2023a, martynenko2025a}. This topic is extremely important considering that \emph{all} constraints discussed in this review necessarily rely on the physics of air showers for the detection.

\myParagraph{On the consistency of analyses}
Any astrophysical deviation from Lorentz symmetry should also manifest in the development of \glspl{EAS}, such that constraints should be derived self-consistently, including \gls{LIV} effects in both the propagation from the source to Earth and in the shower physics. The Pierre Auger Collaboration has been systematically including \gls{LIV} in their analyses, both in the propagation of \glspl{UHECR} and in the shower development~\cite{auger2022a}. Nevertheless, most works in the literature overlook the latter aspect, which could lead to inconsistencies in the derived limits on \gls{LIV} parameters.

\myParagraph{Muon lifetime} The lifetime of muons, which are produced in air showers, can also be affected by Lorentz-symmetry breaking. If Lorentz symmetry is violated, this lifetime could become energy-dependent~\cite{lobo2021a, lobo2024a, lobo2025a}. This would lead to a modification of the expected muon decay rates in \glspl{EAS}, potentially impacting the observed shower profiles and the inferred properties of the primary particles. \citeRefs{lobo2022a, morais2024a} investigated this in the context of \gls{DSR}, showing that the lifetime ($\tau$) of the particles is modified as follows:
\begin{equation}
	\tau = \tau(E) = \tau_0 \, \dfrac{E}{m c^2} \left[ 1 + \dfrac{1}{2 \Eqg} \left( \dfrac{m^2 c^4}{E} - 2 E + \dfrac{E^3}{m^2 c^4} \right) \right] \,,
\end{equation}
wherein $\tau_0$ is the rest-frame lifetime of the particle. This applies to all unstable particles, including pions and muons, among others, which are crucial in the development of air showers. Therefore, this could lead to observable effects in the shower profiles given the non-linear nature of the cascade process.

\section{Critical discussion}
\label{sec:discussion}

%%%%%%%%%%%%%%%%%%%%%%%%%%%%%%%%%%%%%%%%%%%%%%%%%%%%%%%%%%%%%%%%%%%%%%%%%%%%%%%
%%%%%%%%%%%%%%%%%%%%%%%%%%%%%%%%%%%%%%%%%%%%%%%%%%%%%%%%%%%%%%%%%%%%%%%%%%%%%%%
\subsection{Constraints based on threshold effects}
\label{sec:discussion:thresholds}

Modified interaction thresholds can change interaction horizons, making sources more or less visible at certain energies. However, this often presupposes knowledge of the other ingredients entering the relevant equations (see \refsec{sec:propagation}), such as cross sections, density of targets, etc., which are not necessarily known. Moreover, there is no obvious way to distinguish between an interaction horizon and a magnetic horizon (if relevant), which adds further ambiguity.

\myParagraph{Gamma-ray propagation uncertainties}
For gamma rays, the main challenge lies in uncertainties in both the propagation and the source physics. Propagation depends sensitively on the adopted \gls{EBL} model, as well as on assumptions about modified cross sections, as discussed in \citeref{carmona2024b}. At the source, one typically lacks direct knowledge of the emission spectrum, which is instead reconstructed from observations by inverting \refeq{eq:opticalDepth}. If multiple zones contribute to the emission, spectral breaks that mimic \gls{QG} signatures may appear. Moreover, the precise shape of the \gls{HE} cut-off may also matter. Furthermore, the cosmological model, which is usually fixed in this type of analysis, can be important, especially for time-of-flight studies~\cite{staicova2023a}.

An underappreciated difficulty arises from the fact that gamma-ray propagation can be a non-linear process, especially when electromagnetic cascades are involved. The relevant interactions all generate secondary particles that can further interact, namely:
\begin{center}
	\begin{tabular}{r l}
		pair production: & $\gamma + \gamma_\text{bg} \to e^+ + e^-$ \,, \\
		inverse Compton: & $e^\pm + \gamma_\text{bg} \to e^\pm + \gamma$ \,, \\
		vacuum Cherenkov: & $e^\pm \to e^\pm + \gamma$ \,, \\
		photon decay: & $\gamma \to e^+ + e^-$ \,, \\
		photon splitting: & $\gamma \to \gamma + \dots + \gamma$ \,.
	\end{tabular}
\end{center}
Therefore, the possibility exists of intricate feedback loops that could lead to an ``\gls{LIV} cascade'' process. This justifies the Monte Carlo approaches advocated in \citerefs{saveliev2024a, saveliev2025a}. This is particularly important if both photons and electrons are affected by \gls{LIV}, that is, if $\chi_n^\gamma \neq 0$ and $\chi_n^e \neq 0$.

\myParagraph{The \acrshort{GZK} effect}
In the case of \glspl{CR}, most studies~\cite{coleman1997a, bertolami2000a, amelinocamelia2002a, amelinocamelia2005b, stecker2009a, amelinocamelia2010a, torri2018a} have focused on the modifications of the \gls{GZK} threshold, as discussed in \refsec{ssec:uhecr:propagation}. Many of them mistakenly attributed the observed spectral suppression in \glspl{UHECR} to the \gls{GZK} effect. In fact, HiRes~\cite{hires2008a} did commit to this interpretation by explicitly referring to the \gls{GZK} effect in the title of their paper, whereas Auger~\cite{auger2008a} adopted a more cautious approach of reporting on a flux suppression. 

However, it has been known for more than a decade now that protons are a sub-dominant contribution of the \gls{UHECR} flux at these energies~\cite{auger2010c, auger2013a, auger2014a, auger2014j, auger2016a, auger2017c, ta2021a}. A necessary condition for the \gls{UHECR} spectral suppression to be the \gls{GZK} effect is that the \glspl{CR} at the highest energies are protons, which does not seem to be the case according to current observations (see, for example, \citerefs{alvesbatista2019d, anchordoqui2018c, coleman2023a} for reviews). But this is not sufficient. Even if this is true, one would still need to prove that the suppression is due to propagation effects, rather than being intrinsic to the sources.

Therefore, while \gls{QG} effects on the \gls{GZK} threshold may be interesting in their own right and theoretically more tractable, unless the fraction of protons in \glspl{UHECR} can be inferred, it is rather difficult to derive meaningful \gls{QG} constraints. This situation would improve if astrophysical sources of protons above the \gls{GZK} threshold are identified, such that their flux can be studied separately. Perhaps the cosmogenic fluxes from \gls{UHECR} interactions could also be a valuable tool for testing \gls{QG}~\cite{christian2005a, galaverni2008b, scully2011a, cowsik2012a, gorham2012a, auger2022a, reyeshung2023b}.

\myParagraph{The case of \acrshort{UHECR} nuclei}
One could argue that constraints could be derived from the photodisintegration of \gls{UHECR} nuclei. Indeed, this has been explored in several works~\cite{maccione2009a, stecker2009a, saveliev2011a, bietenholz2011a, anchordoqui2018c, auger2022a, guedeslang2022a}. However, applying \gls{QG} frameworks developed for fundamental particles directly to composite systems such as atomic nuclei is far from trivial. Multi-particle states, even if strongly bound, may require a different treatment, as in the case of the ``soccer ball problem''~\cite{amelinocamelia2011a, hossenfelder2014a, amelinocamelia2017c, amelinocamelia2021a}.
In fact, there is no guarantee that it can be applied to protons. Moreover, it is also unclear that processes such as \gls{VC} (see \refsec{sssec:qg:newProcesses}) would apply to \glspl{CR} in a straightforward way, as done in \citerefs{coleman1997a, galaverni2008b, martinezhuerta2017a}. Nevertheless, some studies do take this into account and recompute decay and/or interaction rates for nuclei~\cite{coleman1999a, alfaro2003a, altschul2008a, klinkhamer2010a, diaz2015a, klinkhamer2018a}.

%%%%%%%%%%%%%%%%%%%%%%%%%%%%%%%%%%%%%%%%%%%%%%%%%%%%%%%%%%%%%%%%%%%%%%%%%%%%%%%
%%%%%%%%%%%%%%%%%%%%%%%%%%%%%%%%%%%%%%%%%%%%%%%%%%%%%%%%%%%%%%%%%%%%%%%%%%%%%%%
\subsection{On time-of-flight constraints}

Changes in time of flight are a classic signature of \gls{QG}, as they can predict tiny deviations from standard physics that accumulate over cosmic distances, making astrophysical observations an appealing testing ground. These modifications are measured by comparing the arrival times of two particles of different energies, say $E_1$ and $E_2$, emitted by the same source.
The anatomy of the temporal profile of an astrophysical signal can be studied by dissecting its individual components:
\begin{equation}
	\Delta t_\text{obs}(E_1, E_2) = \Delta t_\text{emi}(E_1, E_2) + \Delta t_\text{src}(E_1, E_2) + \Delta t_\text{prop} + \Delta t_\text{QG}(E_1, E_2)  \,,
	\label{eq:dt_anatomy}
\end{equation}
where:
\begin{itemize}[noitemsep,nolistsep]
	\item $\Delta t_\text{emi}$: intrinsic delays from acceleration and emission at the source, sensitive to the dynamics of the central engine and its immediate surroundings;
	\item $\Delta t_\text{src}$: delays due to interactions with the source environment, including any variability in the light curve;
	\item $\Delta t_\text{prop}$: propagation delays caused by gravitational ($\Delta t_G$) or magnetic fields ($\Delta t_B$);
	\item $\Delta t_\text{QG}$:  the hypothesised \gls{QG} contribution, which is ultimately the quantity of interest.
\end{itemize}
Note that this decomposition is somewhat arbitrary, as some components may overlap or be difficult to disentangle in practice.
Evidently, if the uncertainties from any of these components are larger than $\Delta t_\text{QG}$, the latter cannot be meaningfully constrained. The question is, then, if the other components can be sufficiently well understood to isolate $\Delta t_\text{QG}$.

A condition for using observed time delays is that the detected signal be of primary origin, i.e., emitted directly at the source, rather than composed of secondary particles produced during propagation. Otherwise, $\Delta t_\text{prop}$ needs to be so well understood that propagation uncertainties cannot be masqueraded as $\Delta t_\text{QG}$. This issue is particularly relevant for gamma-ray constraints~\cite{bolmont2022a}, as there is no guarantee that observed photons are primary, and secondaries can be significantly delayed by \glspl{IGMF} (see \refeq{eq:dtB_gamma}).

In the case of \glspl{UHECR}, time-of-flight constraints on \gls{QG} are essentially hopeless because $\Delta t_\text{prop} \gg \Delta t_\text{QG}$, even if intervening magnetic fields are small (see \refsec{ssec:propagation:bFields}). Therefore, for this type of constraint, I will discuss only gamma rays and neutrinos.

The temporal emission profile, $\Delta t_\text{emi}$, directly translates into the usual lightcurves. This term is not a fundamental time profile per se, like the others in \refeq{eq:dt_anatomy}. Instead, it is merely a phenomenological estimator for processes occurring at the source, which include the operation time of the mechanism responsible for the emission, the duration of the acceleration processes, diffusion time-scales, etc. Nevertheless, it is useful to simply lump all of these together and use $\Delta t_\text{emi}$ as a placeholder for all processes happening within the boundaries of a certain region of space that delimits the emitter. A detailed discussion on the role of source-intrinsic effects on \gls{LIV} studies can be found in \citeref{levy2024a}.

Typical sources used for \gls{QG} constraints include \glspl{GRB}. These objects emit a burst of gamma rays, lasting from milliseconds to minutes, often followed by an afterglow that can last for days to weeks~\cite{piran2004a, gehrels2009a, berger2014a, kumar2015a, dai2017b, peer2024a}. The electromagnetic lightcurves of \glspl{GRB} are often complex, with multiple peaks and substructures, but they share some common features~\cite{paczynski1986a, goodman1986a, rees1992a, meszaros1993a, sari1998a, zhang2004a}. A general parametrisation for the emission profile of \glspl{GRB} can be written as
\begin{equation}
	\phi(E) \equiv \dfrac{\dd^3 N}{\dd E \, \dd A \, \dd t} \propto t^{-a} E^{-b} \,,
	\label{eq:fluxGRB}
\end{equation}
where the exact values of $a$ and $b$ depend on the type of \gls{GRB} (short or long) and the exact stage of emission (prompt, afterglow), with closure relations establishing links between these parameters depending on the underlying physical processes~\cite{zhang2004a, gao2013a, srinivasaragavan2020a}. An extensive list was presented by~\citet{gao2013a}. In the case of neutrinos, since there has been no confirmed detection yet~\cite{icecube2017d, ayalasolares2019a, antares2021b, icecube2022e, icecube2023b}, one can only speculate about their emission profile, which is expected to be similar to that of gamma rays, but with some delay due to the different production mechanisms~\cite{pitik2021a}.

Another class of source widely used for \gls{QG} constraints are \glspl{AGN}. They can exhibit flares lasting from minutes to days~\cite{ulrich1997a, dermer2016a, romero2017a, padovani2017a, blandford2019a}. Within the \gls{AGN} paradigm, blazars are a subclass of \gls{AGN} with jets pointing towards Earth~\cite{urry1995a, padovani2017a}.
Flaring activity and periodicity have been observed across the whole electromagnetic spectrum in the lightcurves of several blazars such as Mrk~501~\cite{hegra1997a, magic2007c, nustar2015a, hawc2017b, magic2018c, hess2019a, bhatta2019a, magic2020b},  PKS~2155-304~\cite{hess2007d, hess2010b}, among others~\cite{gaidos1996a, veritas2013b, lin2017b}.  Unlike \glspl{GRB}, \glspl{AGN} do not have a typical electromagnetic lightcurve, with different sub-classes of these objects exhibiting different variability patterns~\cite{wagner1995a, ghisellini2009c, nieppola2009a, foschini2011a, sandrinelli2016a, rajput2020a}. Lightcurves of \glspl{AGN} are not really well understood, despite the many models proposed (e.g., \cite{begelman2008a, rieger2008a, giannios2009a, levinson2011a, barkov2012a, bhatta2020a, sobacchi2023a, smialkowski2025a}). 

The neutrino lightcurves associated with \glspl{AGN}, too, are unknown. There are indications of association with \gls{HE} neutrinos from the blazar TXS~0506+056~\cite{icecube2018b}, with repeated activity~\cite{icecube2018a}. Moreover, dozens of neutrinos have been detected coinciding with the \gls{AGN} NGC~1068~\cite{icecube2022c}, although, to my knowledge, there has been no study reporting on the temporal emission profile of source to date~\cite{icecube2025e}, which seems steady in high-energy gamma rays over human timescales. There are also hints of neutrino emission from the flaring blazar PKS~0735+178~\cite{veritas2023a, sahakyan2023a}.

The few results briefly mentioned above illustrate the complexity of the problem. The intrinsic time profile, $\Delta t_\text{emi}$, is not well known, not for gamma rays and certainly not for neutrinos, although correlations between these messengers are expected if they are produced through hadronic processes. For \glspl{GRB}, the common features and the general trend parametrised through \refeq{eq:fluxGRB} provide a somewhat cleaner picture than \glspl{AGN}, reducing the uncertainties in $\Delta t_\text{emi}$. In fact, the short duration of the prompt emission phase, typically lasting from milliseconds to minutes, provides a natural upper limit on $\Delta t_\text{emi}$ which enables more stringent constraints on $\Delta t_\text{QG}$, especially for cosmologically distant sources. At the moment, this is the most promising class of sources for \gls{QG} constraints based on time of flight, and until neutrinos are detected from \glspl{GRB}, gamma rays will continue to be the primary high-energy messenger for these studies.

There is also a geometrical component that goes into the emission term ($\Delta t_\text{emi}$), which depends on the size of the emission region and the distance to the source. The most evident example is that of a jet with a given opening angle slightly misaligned with respect to the line of sight. The particles emitted from different parts of the jet can arrive at different times due to the finite speed of light. If the instrument can resolve this region or object well, this source will be treated as extended, and the geometrical time delays can be more easily accounted for. But if the source appears point-like, these geometrical time delays may be mistakenly absorbed into another component. 

The term $\Delta t_\text{prop}$ depends on the properties of the \gls{IGM} and \gls{ISM}, which are also poorly constrained. The two contributions to this term are $\Delta t_G$ and $\Delta t_B$, and they will be discussed separately below, under simplifying assumptions. The goal is not to provide accurate estimates, but rather to illustrate the order of magnitude of these effects, and how they compare to $\Delta t_\text{QG}$, under typical astrophysical conditions.

One might be tempted to conclude that uncertainties are too large, rendering any Lorentz-symmetry constraint based on time of flight meaningless. However, the situation is not as bleak as it may seem, due to the chromatic (energy-dependent) nature of these effects, which can be exploited to disentangle the different components. 
The individual terms of \refeq{eq:dt_anatomy} can be energy-dependent, such that the observed time delay between two particles of different energies, $\Delta t_\text{obs}(E_1, E_2)$, is not necessarily equal to $\Delta t_\text{QG}(E_1, E_2)$. For instance, $\Delta t_{G}$ is energy-independent (see \refeq{eq:dtGrav}), but $\Delta t_{B} \propto E^{-a_{t_B}}$ (see eqs.~\ref{eq:dtB_gamma} and~\ref{eq:dtB_CR}), wherein $a_{t_B} \sim [-2.5, -2.0]$ may itself be energy-dependent. This is often the case, as higher-energy particles may be accelerated and emitted earlier or later than lower-energy particles, depending on the specific mechanisms involved. Similarly, $\Delta t_\text{emi}$ can be energy- and position-dependent if the emission region is extended and different parts of it emit particles of different energies at different times.

%  The expansion of the universe affects the propagation of particles, leading to time delays that depend on the cosmological parameters and the redshift of the source. However, these effects are generally well understood and can be accounted for in the analysis.

% %%%%%%%%%%%%%%%%%%%%%%%%%%%%%%%%%%%%%%%%%%%%%%%%%%%%%%%%%%%%%%%%%%%%%%%%%%%%%%%
% %%%%%%%%%%%%%%%%%%%%%%%%%%%%%%%%%%%%%%%%%%%%%%%%%%%%%%%%%%%%%%%%%%%%%%%%%%%%%%%

%%%%%%%%%%%%%%%%%%%%%%%%%%%%%%%%%%%%%%%%%%%%%%%%%%%%%%%%%%%%%%%%%%%%%%%%%%%%%%%
%%%%%%%%%%%%%%%%%%%%%%%%%%%%%%%%%%%%%%%%%%%%%%%%%%%%%%%%%%%%%%%%%%%%%%%%%%%%%%%
\subsection{Identifying the underlying Lorentz-breaking framework}

In previous sections, I discussed extensively how Lorentz-violating effects can manifest in the propagation of high-energy cosmic messengers, and how these effects can be used to constrain the underlying \gls{QG} frameworks. However, that is not an easy task at the moment. For starters, consider the following question: \textit{can we distinguish between different \gls{LIV} and \gls{DSR} frameworks based on observational data?}

Take the Breit-Wheeler pair production process, for instance (see \refsec{sssec:propagation:interactions:photons}). Consider a photon-only modification of the dispersion relation similar to \refeq{eq:mdr_simple}. To leading order, the minimum energy ($E_\text{thr}$) a high-energy photon must have in order to produce an electron-positron pair when interacting with a low-energy background photon of energy $\varepsilon$ is~\cite{carmona2020a}:
\begin{align}
	E_{\text{thr}}^\text{SR} &= \dfrac{m_e^2 c^4}{\varepsilon} \,, \\[6pt]
	E_{\text{thr}}^\text{LIV} &\approx \dfrac{m_e^2 c^4}{\varepsilon} \, \left[ 1 + \eta_\text{LIV} \dfrac{m_e^4 c^8}{\varepsilon^3 \, \Eqg} \right] \,, \\[6pt]
	E_{\text{thr}}^\text{DSR} &\approx \dfrac{m_e^2 c^4}{\varepsilon} \, \left[ 1 + \eta_\text{DSR} \dfrac{m_e^2 c^4}{\varepsilon \, \Eqg} \right]  \,,
\end{align}
where $\eta_i$ are dimensionless constants which, in the notation adopted in this review, would translate to $\chi_1^\gamma$. 
Note that in the \gls{DSR} case, the threshold correction arises from the combined effect of the modified dispersion relation and the deformed momentum composition law.

The fact that, for \gls{LIV}, the correction scales as $m_e^4 c^8 / \varepsilon^3$, whereas for \gls{DSR} it scales as $m_e^2 c^4 / \varepsilon$, implies that the former affects lower-energy measurements far more strongly than the latter~\cite{alvesbatista2025a}. Moreover, the different dependence on the background photon energy $\varepsilon$ suggests that, in principle, one could discriminate between the two frameworks by systematically mapping the threshold modifications at different energy bands, though degeneracies are to be expected. Additional observables such as those discussed in \refsec{ssec:qg:phenomenology} should be combined to help break these degeneracies, particularly time-of-flight measurements, which probe complementary aspects of the same kinematical modifications.

Even if one could experimentally distinguish \gls{DSR} and \gls{LIV} (and perhaps another type of framework), one would still face the deeper question of interpretation, whether an observed threshold anomaly truly originates from an underlying \gls{QG} theory, such as those described in \ref{ssec:qg:theories}, or instead from something else. 
Addressing this requires a systematic synthesis of the various phenomenological consequences predicted by competing \gls{QG} frameworks, followed by a rigorous confrontation with data.

%%%%%%%%%%%%%%%%%%%%%%%%%%%%%%%%%%%%%%%%%%%%%%%%%%%%%%%%%%%%%%%%%%%%%%%%%%%%%%%
%%%%%%%%%%%%%%%%%%%%%%%%%%%%%%%%%%%%%%%%%%%%%%%%%%%%%%%%%%%%%%%%%%%%%%%%%%%%%%%
\subsection{Quantum gravity and the dark sector}

Whether the phenomenon we call \gls{DM} is an ontic entity in nature (a particle or field), or whether it is an epistemological construct to explain certain phenomena, any consistent \gls{QG} theory should, in principle, encompass it. \Gls{QG} effects could potentially influence the properties and behaviour of \gls{DM}, as well as its interactions with \gls{SM}.

This connection has received surprisingly little attention in the literature, although there have been some attempts to explore it in the context of modified gravity theories (e.g., \citerefs{ho2011a, ho2012a, smolin2017a}). Nevertheless, very few works have systematically investigated the possible interplay between \gls{QG} effects and \gls{DM} phenomenology, especially from an observational perspective. 
In what follows I entertain some of these hypotheses, making the connection with potential phenomenological signatures in high-energy cosmic messengers.

\bigskip
\Glspl{ALP} are today well-motivated \gls{DM} candidates~\cite{bertone2005a, duffy2009a, bertone2010a}. Although the original \gls{QCD} axion proposed in the 1970s~\cite{peccei1977a, peccei1977b, weinberg1978a, wilczek1978a} to solve what is known as the strong \emph{CP} ``problem''\footnote{This is not a problem per se. It might simply be a coincidence that the \gls{QCD} \emph{CP}-violating parameter $\theta$ is so small. Nevertheless, such apparent fine-tuning~\cite{zanderighi2020a} may actually point to an yet-unknown mechanism that explains the smallness of this value; the axion solution remains an elegant theoretical proposal.} is no longer considered a viable \gls{DM} candidate, more general \glspl{ALP} arise naturally in certain extensions of the \gls{SM}, including string theory~\cite{arvanitaki2010a}, some of which are Lorentz-violating.

The main manifestation of \glspl{ALP} is their coupling to photons in the presence of external magnetic fields~\cite{raffelt1988a}, in a very similar way to neutrino oscillations (see \refsec{ssec:propagation:oscillations}). The propagation theory discussed in \refsec{sec:propagation} can be directly applied to this case, with photons interacting during propagation~\cite{hochmuth2007a, deangelis2008a, simet2008a, deangelis2011a, deangelis2013a, deangelis2013a_1, horns2016a, batkovic2021a, choi2021a, galanti2022b}, possibly perceiving a more transparent or more opaque universe depending on the \gls{MDR} and the underlying \gls{QG} framework. 

Therefore, the same theoretical framework that predicts the \gls{QG} effects discussed here may also predict the existence of \gls{ALP} \gls{DM}, and vice versa. This opens up the possibility of using astrophysical observations to simultaneously probe both \gls{QG} and the nature of \gls{DM}. In fact, the absence of these signatures might also be a consequence of the treatment of these two phenomenologies in isolation, whereas they might be intimately connected.

\bigskip
There are models that predict that the existence of \gls{DM}~\cite{zlosnik2007a, zlosnik2008a} and the very structure of spacetime~\cite{zlosnik2018a} are both emergent phenomena resulting from the spontaneous breaking of local Lorentz invariance. In these models, the vacuum state of the theory does not respect local Lorentz symmetry, leading to the emergence of a preferred frame or direction in spacetime. This spontaneous symmetry breaking gives rise to new degrees of freedom that can be interpreted as \gls{DM} particles.

For instance, aether-type theories~\cite{jacobson2001a, foster2006a, eling2006a} are based on modification of \gls{GR} in which spacetime is endowed with a dynamical field — the \emph{aether} — that defines a preferred local rest frame. While general covariance is preserved, some of these theories spontaneously break local Lorentz invariance~\cite{jacobson2004a, mattingly2005a}. The aether field introduces additional propagating modes whose collective dynamics can potentially mimic the effects of cold \gls{DM}~\cite{zlosnik2007a, eling2006a}. Moreover, the dynamics of this field can act as a source of \gls{DE}~\cite{townsend2022a}, providing a unified framework to address both dark components of the universe as emergent phenomena from Lorentz-violating dynamics.

In certain limits, some aether theories become closely related to Ho\v{r}ava-Lifshitz gravity~\cite{horava2009a}, another Lorentz-violating framework, which also predicts \glspl{MDR}. This framework has been explored as a possible explanation for \gls{DM}~\cite{mukohyama2009a, blas2012a, bassani2025a} and \gls{DE}~\cite{saridakis2010a, wang2017a}, and it shares conceptual ground with other emergent-gravity approaches, such as mimetic gravity~\cite{chamseddine2013a}. Frameworks like these provide concrete theoretical laboratories for exploring how Lorentz violation and preferred-frame physics could seed the dark sector.

\bigskip
It is scientifically sound to treat \acrshort{QG}-induced Lorentz breaking and dark-sector physics as \emph{coupled} hypotheses rather than independent phenomena. In fact, this provides a stronger constraining power than treating them in isolation. Nevertheless, the two phenomenologies might as well be independent.

For instance, indirect searches for \gls{DM} signatures based on new \acrshort{QG}-motivated particles would benefit from incorporating \gls{QG} effects into the propagation of these particles from source to observer, and from predicting multi-messenger signatures. One might be tempted to claim that these can be conservatively treated in isolation, but this is not necessarily the case, since, by hypothesis, both phenomena are correlated.
Analyses that incorporate both aspects simultaneously, for example, by modelling how \glspl{MDR} affect the observational signatures of hypothetical \gls{DM} particles, can take advantage of multi-messenger data to yield tighter and more self-consistent constraints. From an epistemological perspective, this avoids the risk of overclaiming exclusions based on incomplete treatments and provides a more robust and falsifiable approach to these problems.
\section{Outlook}
\label{sec:outlook}

Lorentz symmetry is one of the canons of modern physics. It is not merely a convenient postulate, but a structural principle woven into the fabric of both relativity and \gls{QFT}. To violate it would be to glimpse a deeper structure of spacetime, perhaps one emerging from a fundamental quantum-gravitational substratum where familiar notions such as locality and causality vanish into something more fundamental.

Practical limitations prevent us from probing these ideas directly in terrestrial laboratories, so we turn to the cosmos as a laboratory. High-energy astrophysical messengers reach energies far beyond what human-made accelerators can attain, and traverse large distances, amplifying tiny effects that could carry imprints of new physics.

At the dawn of the era of multi-messenger astrophysics, the opportunity to test these ideas is extraordinary -- but so is the need for caution. The astrophysical environments that produce these messengers are complex, and the media through which they travel even more so. Small uncertainties in either the source or the propagation models can easily mimic or conceal the delicate imprints of the new physics being sought. Thus, before interpreting an anomaly as evidence of deviations from Lorentz symmetry or a signature of \gls{QG}, one must first ensure a deep understanding of the astrophysics itself, including correlated systematics, model degeneracies, and the theoretical assumptions underlying each type of study. 

Even in this case, the challenge of underdetermination remains. Data alone rarely points to a single interpretation, as different theoretical frameworks can often explain the same observational anomaly by adjusting a few parameters or assumptions. Genuine progress, then, comes from designing tests that can actually exclude certain hypotheses rather than accommodating potential ambiguities. 

The multi-messenger framework, properly understood, is not merely an observational tool but an epistemological strategy. Any single messenger channel is fraught with astrophysical uncertainties and model dependencies that can easily mislead interpretations. Cross-messenger comparisons provide a way to break degeneracies and isolate robust signatures of new physics. Whether Lorentz symmetry withstands further scrutiny or reveals subtle violations under extreme conditions will profoundly influence our understanding of spacetime and, perhaps, of \gls{QG}. The question is no longer whether to search for these effects, but how to design tests capable of disentangling genuine deviations from the intricate astrophysical backgrounds in which they may be concealed. Ultimately, the quest to test Lorentz symmetry in the cosmos is as much a test of our ability to separate fundamental physics from astrophysical complexity as it is a probe of the ultimate nature of spacetime.

%%%%%%%%%%%%%%%%%%%%%%%%%%%%%%%%%%%%%%%%%%%%%%%%%%%%%%%%%%%%%%%%%%%%%%%%%%%%%%%
\section*{Acknowledgements}

I acknowledge support from the Agence Nationale de la Recherche (ANR), project ANR-23-CPJ1-0103-01.
This work falls within the scope of the COST Action CA23130 ``Bridging high and low energies in search of quantum gravity'', funded by the European Cooperation in Science and Technology (COST).

%%%%%%%%%%%%%%%%%%%%%%%%%%%%%%%%%%%%%%%%%%%%%%%%%%%%%%%%%%%%%%%%%%%%%%%%%%%%%%%
%%%%%%%%%%%%%%%%%%%%%%%%%%%%%%%%%%%%%%%%%%%%%%%%%%%%%%%%%%%%%%%%%%%%%%%%%%%%%%%	
% \small

% Generated with BibLaTeX/Biber, BibStyleRAB, and biblatex2bibitem.
% Static bibliography: no BibLaTeX or Biber is needed to compile main.tex.

\end{document}